\documentclass[aps,prl,10pt,twocolumn,groupedaddress,nofootinbib,
               floatfix,longbibliography]{revtex4-2}
\usepackage{amsmath,amssymb,bm,graphicx}
\usepackage{microtype}
\usepackage[dvipsnames]{xcolor}
\usepackage[colorlinks=true,linkcolor=MidnightBlue,citecolor=MidnightBlue,
            urlcolor=MidnightBlue]{hyperref}
\graphicspath{{figs/}}
\newcommand{\sincH}{\operatorname{sinhc}}
\newcommand{\smref}[1]{\hyperref[sec:sm#1]{S#1}}
\newcommand{\bk}{\mathbf{k}}
\newcommand{\bu}{\mathbf{u}}
\newcommand{\bq}{\mathbf{q}}
\newcommand{\Rs}{R_\star}
\newcommand{\tr}{\tau_{\rm rel}}
\newcommand{\geff}{g_{\rm eff}}
\newcommand{\rdm}{\rho_{\rm dm}}
\newcommand{\Gd}{\Gamma^{(c)}}
\newcommand{\Neq}{N_{\rm eq}}
\newcommand{\te}{t_{\rm e}}
\newcommand{\erf}{\operatorname{erf}}
\newcommand{\papertitle}{Unsuppressed Capture of Dark Matter Waves into
Weakly Bound Gravitational States}
\hypersetup{pdftitle={\papertitle},pdfauthor={Bin Xu}}

\newcommand{\heading}[1]{\par\textit{#1}---\ignorespaces}

\begin{document}
\title{\papertitle}
\author{Bin Xu}
\email[Contact author: ]{binxu@kias.re.kr}
\affiliation{School of Physics, Korea Institute for Advanced Study,
Seoul, 02455, Republic of Korea}

\begin{abstract}
Contact self-interactions can capture ultralight dark matter into states
gravitationally bound to a star or a black hole. At weak binding these
states are much slower than the incident wind, and their relaxation time
was predicted to grow as $M^{-4}$ for decreasing host mass $M$. We show
that each weakly bound level is instead filled and emptied like a free
mode at rest, at a rate independent of $M$. Two wind waves crossing at
nearly right angles can pass almost all their kinetic energy to a third
wave, which leaves the fourth slow enough to be bound. Such collisions
occupy little phase space, but the normalization of the bound state
compensates for this. The result holds in a steady random-phase wind,
with weak coupling taken before weak binding. The drift of the wind favors
loss over stimulated capture. Around the Sun this damping extends beyond
weak binding, up to a particle mass near $10^{-13}$ eV, and the direct
channel alone gives a ground-state density at Earth of at most about $0.1\%$ of
the local dark matter density. Earlier simulations showed the central density
growing in this range. We reproduce this growth in a closed box, where the
wind loses its momentum, but find none once the wind is replenished.
\end{abstract}
\maketitle

A static gravitational potential alone cannot capture an incident
wave. If dark matter interacts with itself, however, two waves can
scatter so that one ends up in a gravitationally bound state while the
other carries away the excess energy~\cite{Budker:2023sex}. This
process matters for searches for dark matter bound to the
Sun~\cite{GNOME:2025solarhalo,Giffin:2026earth} and for models of
axion clouds around black
holes~\cite{GomezGomez:2026,Branco:2026,Bottaro:2026bh}.

When the binding is weak, capture looks inefficient. The bound state
is much slower than the incident waves, so a collision has to leave
one wave nearly at rest. Budker \emph{et al.} argued that this is rare
and estimated that the relaxation time grows as $M^{-4}$ for
decreasing host mass $M$~\cite{Budker:2023sex}. This
scaling was adopted for the collisional depletion of clouds around
primordial black holes~\cite{Branco:2026} and in a model of clouds
around stars and compact objects~\cite{GomezGomez:2026}. At stronger
binding the occupation was expected to grow exponentially. Around the Sun
this would begin at a particle mass of about
$1.7\times10^{-14}$ eV~\cite{Budker:2023sex,Giffin:2026earth}. For black
holes, Bottaro \emph{et al.} recently found net ground-state decay up to
about seven times the binding at which growth was expected, but left open why field
simulations~\cite{Budker:2023sex} show growth~\cite{Bottaro:2026bh}.

\begin{figure}[t]
\centering
\includegraphics[width=\columnwidth]{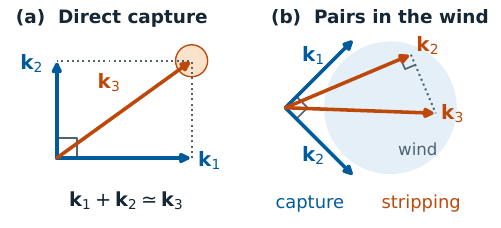}
\caption{(a) In direct capture, the outgoing momentum $\bk_3$ lies within
$O(1/\Rs)$ of the sum of two nearly perpendicular momenta (disk). (b)
Pairs of wind waves that set the two rates. The shaded disk is the wind,
displaced from the origin by its drift. Stimulated capture needs
$\bk_1\perp\bk_2$. Stripping needs $\bk_2\perp\bk_3-\bk_2$, a smaller
opening angle.}
\label{fig:res}
\end{figure}

We find that the slowdown is absent. Capture requires a small momentum
\emph{mismatch} $\bk_1+\bk_2-\bk_3$ among the three fast waves, but the
momenta themselves can be large [Fig.~\ref{fig:res}(a)]. Two waves
crossing at nearly right angles meet this condition at any speed,
because they can hand almost all their kinetic energy to the outgoing
wave. As the binding weakens, each fixed level is filled and emptied
with the same coefficients, or collision kernel, as a zero-momentum mode
in a homogeneous gas~\cite{Semikoz:1997,Zhu:2022}, even though the host
breaks translation symmetry. The rates then depend on the wind but not
on $M$ or on the level. Linear transfer out of a fixed level vanishes in
the same limit, even after summing over all other bound states. For our
benchmark wind, a drifting Maxwellian, the relaxation time approaches
$0.283$ in units of the kinetic time in Eq.~\eqref{eq:xi}.

The same kernel tells us whether the bound occupation grows or decays.
Stimulated capture and its inverse, stripping, draw on pairs of waves
with different opening angles [Fig.~\ref{fig:res}(b)], and the drift of
the wind favors stripping. The speed and angular distributions alone do
not fix the sign: two winds that share both can have opposite net rates.
Coulomb rates extend the damping to stronger binding, up to the later
onset of growth in Ref.~\cite{Bottaro:2026bh}. Our field simulations trace
the earlier evidence for growth to a closed box, in which the wind loses its
momentum.

\begin{figure*}[t]
\centering
\includegraphics[width=\textwidth]{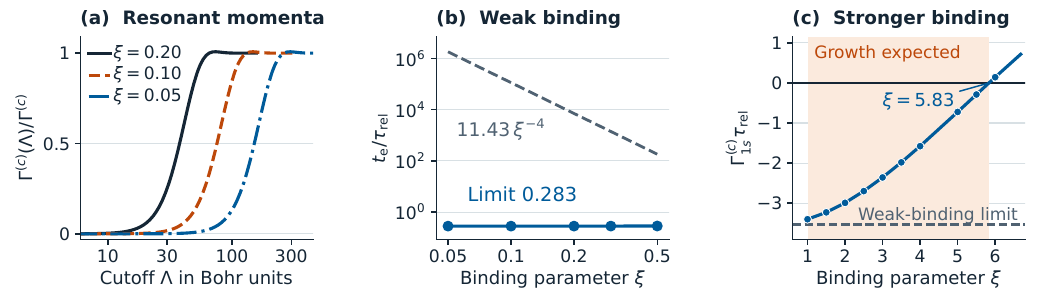}
\caption{Direct $1s$ rates in the drifting Maxwellian wind with $b=1$. (a) Net Born
rate from momenta $k_1\Rs,k_2\Rs<\Lambda$, divided by the
full rate. It builds up near $\Lambda=2\pi/\xi$ and can exceed unity
because gain and loss have opposite signs. (b) The relaxation
time approaches $0.283\,\tr$. The dashed curve is the estimate of
Ref.~\cite{Budker:2023sex}. (c) Net rate with Coulomb waves (circles).
In the shaded range, $1\lesssim\xi<5.83$, growth was
expected~\cite{Budker:2023sex,Giffin:2026earth,GomezGomez:2026} but the rate
is negative.}
\label{fig:scaling}
\end{figure*}

\heading{Setup and assumptions}
At high occupation, bosons of mass $m$ with contact coupling
$g$ around a point mass $M$ obey the classical field equation
($\hbar=c=1$)~\cite{Hui:2021tkt,Centers:2019dyn}
\begin{equation}
 i\partial_t\psi=\left[-\frac{\nabla^2}{2m}-\frac{\alpha}{r}
                         +g|\psi|^2\right]\psi,\qquad \alpha=GMm .
 \label{eq:gp}
\end{equation}
Without the cubic term, the bound states are hydrogenic with Bohr
radius $\Rs=1/(m\alpha)$. For a wind with speed scale $v_0$ and
asymptotic number density $n=\rdm/m$, we define the binding parameter
and the kinetic
time~\cite{Budker:2023sex,Levkov:2018kau,Chen:2021oot,Jain:2024}
\begin{equation}
 \xi=\frac{2\pi}{mv_0\Rs}=\frac{2\pi\alpha}{v_0},\qquad
 \tr=\frac{mv_0^2}{g^2n^2}.
 \label{eq:xi}
\end{equation}
The parameter $\xi$, written $\xi_{\rm foc}$ in
Ref.~\cite{Budker:2023sex}, is the de Broglie wavelength divided by the
Bohr radius. Weakly bound, or shallow, states have $\xi\ll1$.
Reference~\cite{Budker:2023sex} calls $\tr$ the relaxation time, a name
we reserve for the $e$-folding time $\te$ of the bound occupation.

We assume a steady wind whose waves have random phases (a maintained
random-phase bath). We derive the rates to order $g^2$ at fixed binding
and then take $\xi\to0$ at fixed $t/\tr$. The order matters. A state
with principal quantum number $\nu$ has $E_i=-m\alpha^2/(2\nu^2)$, so
$|E_i|\tr=(\xi/2\pi)^2/(2\nu^2\geff^2)$ vanishes as $\xi\to0$ at fixed
$\geff=gn/(mv_0^2)$. With the limits reversed, collisions would act
before the level could be resolved in energy. Resolving a level requires
kinetic widths and differential mean-field shifts that are small
compared with the relevant gaps. Within a degenerate shell we quote
rates for the individual hydrogenic states (Appendix~\ref{app:exchange}).

\heading{Capture and stripping rates}
Let $f(\bk)$ be the occupation of the incident wave with momentum
$\bk$, so that $n=\int[dk]f(\bk)$ with $[dk]=d^3k/(2\pi)^3$. The
direct process $\bk_1+\bk_2\leftrightarrow i+\bk_3$ changes the mean
occupation $N_i$ of level $i$ by~\cite{Budker:2023sex,Bottaro:2026bh}
\begin{align}
 \left.\dot N_i\right|_c &= S_i+\Gd_i N_i,\quad
 \Gd_i=\Gamma_{1i}-\Gamma_{2i},\label{eq:ode}\\
 \begin{pmatrix}S_i\\\Gamma_{1i}\\\Gamma_{2i}\end{pmatrix}
 &=4\pi g^2\!\int\!\prod_{j=1}^3[dk_j]\,\delta(\Delta\omega)
 |M_i|^2
 \begin{pmatrix} f_1f_2f_3\\ f_1 f_2\\ 2f_2 f_3\end{pmatrix}.
 \label{eq:kernel}
\end{align}
Here $f_j=f(\bk_j)$,
$\Delta\omega=\omega_{k_1}+\omega_{k_2}-\omega_{k_3}-E_i$ and
$\omega_k=k^2/(2m)$. The overlap
$M_i=\int d^3r\,\phi_i^*\psi_{\bk_3}^*\psi_{\bk_1}\psi_{\bk_2}$
contains the normalized bound state and incoming Coulomb waves of unit
incident amplitude.

The source $S_i$ sets the initial growth of an empty level. Stimulated
capture ($\Gamma_{1i}$) adds to the occupation already present, and
stripping ($\Gamma_{2i}$), in which a wind wave knocks the bound wave
out, reduces it. If stripping wins, this channel drives the level to
$\Neq=S_i/|\Gd_i|$ in an $e$-folding time $\te=1/|\Gd_i|$. If stimulated
capture wins, the occupation grows exponentially. These ``direct'' rates
leave out exchange between bound levels.

\heading{Direct capture at weak binding}
For plane waves (the Born approximation), the overlap is the
bound-state wave function in momentum space, $M_i=\tilde\phi_i^*(\bq)$
with $\bq=\bk_1+\bk_2-\bk_3$. At fixed $i$ its width is of order
$1/\Rs$. As both the momentum mismatch and the binding energy vanish,
energy conservation requires
\begin{equation}
 k_1^2+k_2^2=|\bk_1+\bk_2|^2,\qquad \bk_1\cdot\bk_2=0 .
 \label{eq:right}
\end{equation}
To count the available phase space, let $\eta=1/(mv_0\Rs)=\xi/(2\pi)$.
For typical wind momenta, the opening angle must lie within $O(\eta)$ of
$90^\circ$, and both angles of $\bk_3$ within $O(\eta)$ of the direction
of $\bk_1+\bk_2$. The phase space therefore shrinks as $\eta^3$. Because
the bound state is normalized, $|\tilde\phi_i|^2$ grows as $\Rs^3$,
which compensates this loss exactly. Reference~\cite{Budker:2023sex}
took the overlap to be small for typical wind momenta, where $|\bq|$ is
usually of order $mv_0$. Nearly perpendicular pairs are the exception,
and that estimate does not include them.

The attraction of the host enhances slow
waves~\cite{Kim:2022focusing}, but the contribution of
a speed interval around zero vanishes as the interval shrinks. For the
fast waves that carry the resonance, the Coulomb distortion disappears
as the binding weakens. Coulomb and plane waves therefore give the same
kernel (Appendix~\ref{app:limit} and \hyperref[sm:start]{Supplemental Material},
Sec.~\smref{5}).

Let $\bu=\bk/(mv_0)$ and
$P(\bu)d^3u=f(\bk)[dk]/n$, so that $P$ is the velocity distribution in
units of $v_0$. We assume that $P$ is bounded, piecewise smooth and
rapidly decaying. For velocities drawn independently from $P$, let $p_X$
and $p_Y$ be the probability densities of $X=\bu_1\cdot\bu_2$ and
$Y=\bu_2\cdot(\bu_2-\bu_3)$. Capture needs two perpendicular wind waves,
$X=0$. In stripping, $\bk_3$ is incident and the two outgoing waves are
perpendicular. Since $\bu_1=\bu_3-\bu_2$, this means $Y=0$. For every
fixed level we find
\begin{align}
 \Gd_i\tr &\longrightarrow \mathcal G=4\pi[p_X(0)-2p_Y(0)],
 \label{eq:main}\\
 S_i\tr &\longrightarrow 4\pi\,\mathbb E\!\left[
  \delta(X) f\big(mv_0(\bu_1+\bu_2)\big)\right],
 \label{eq:source}
\end{align}
where $\mathbb E$ averages over $P$. These are the coefficients of a
free mode at rest in the host frame, so $2s$ fills as fast as $1s$
although the two have different spatial profiles. This fixed-level result
does not give the total injection into all bound states, because highly
excited levels need not have reached the limit.

\begin{figure}[t]
\centering
\includegraphics[width=\columnwidth]{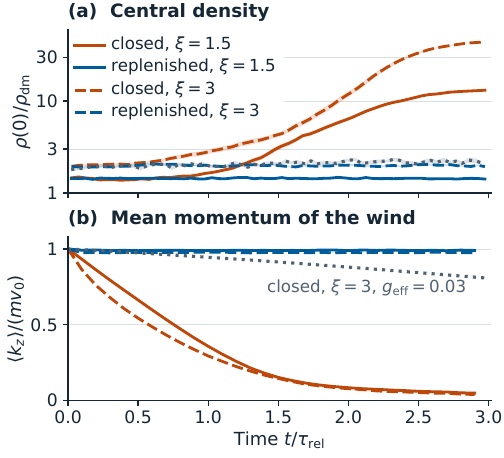}
\caption{Simulations in a periodic box as in Ref.~\cite{Budker:2023sex}.
(a) The central density grows in a closed box (rust) but not when the
wind is replenished (blue). (b) In the closed box, scattering off the Sun
removes the mean momentum of the wind. Each curve averages 32 runs, at
$\geff=0.006$ unless marked. The dotted curves show a closed box at larger
coupling, where $3\tr$ is 25 times shorter and most of the momentum remains.
Bands are standard errors (Sec.~\smref{3}).}
\label{fig:box}
\end{figure}

\heading{Relaxation time for a Maxwellian wind}
We now take a Maxwellian wind with a drift along $\hat{\mathbf z}$,
\begin{equation}
 P_b(\bu)=\pi^{-3/2}e^{-|\bu-b\hat{\mathbf z}|^2},\qquad
 b=v_{\rm drift}/v_0 ,
 \label{eq:max}
\end{equation}
whose velocity dispersion is $v_0/\sqrt2$ per component. For the
benchmark $b=1$~\cite{Budker:2023sex}, Eq.~\eqref{eq:main} gives
\begin{equation}
 \Gd_i\tr\to-3.534,\qquad \te/\tr\to0.283 .
 \label{eq:bench}
\end{equation}
At $\xi=0.05$, two independent Born quadratures give
$\Gd_{1s}\tr=-3.5337$ (Sec.~\smref{1}). The earlier
estimate~\cite{Budker:2023sex} is longer by a factor
$\simeq40\,\xi^{-4}$ [Fig.~\ref{fig:scaling}(b)].

Figure~\ref{fig:scaling}(a) shows where the difference comes from. In
Bohr units, the momenta $\mathbf p_j=\bk_j\Rs$ that dominate the rate
lie near $V=2\pi/\xi$ and become arbitrarily large as the binding
weakens. Reference~\cite{Budker:2023sex} treated the momentum integral
as a constant, as if it converged at fixed $\mathbf p_j$. Following the
resonance to larger momenta gives a factor $V^4$, which cancels the
apparent $\xi^4$ suppression (Appendix~\ref{app:cut}). The finite limit
also removes the explicit $M^{-4}$ scaling of the collisional depletion
time for a primordial black hole in a fixed bath [Eq.~(2.5) of
Ref.~\cite{Branco:2026}]. Absorption by the horizon is a separate
effect.

The occupation saturates at $\Neq\simeq0.885 f(\mathbf0)$
(Appendix~\ref{app:directions}), where $f(\mathbf0)$ is the wind
occupation at zero velocity in the host frame. Each weakly bound level
thus reaches 88\% of the phase-space density of the wind at rest,
whatever the mass of the host. The bound density is still low, because
the state fills a large volume. At the direct plateau its central value
keeps the scaling of Ref.~\cite{Budker:2023sex},
$\rho_{1s}(0)/\rdm=\Neq/(\pi n\Rs^3)\simeq0.0186\,\xi^3$.

In periodic Gross--Pitaevskii simulations at $\xi=0.7$ and $\geff=0.01$,
where the $1s$ level is well resolved in energy, the early occupation of an
initially empty level is $0.89\,[0.60,1.20]$ times the kinetic prediction
($95\%$ interval). The source of Ref.~\cite{Budker:2023sex} would give about
$160$ times less. At stronger coupling, fits through $2\tr$ to runs at $\xi=0.3$
and $0.7$ favor a common refilling time over $\xi^{-4}$ scaling.
Section~\smref{3} gives the dependence on the fit window.

\heading{Transfer between bound levels}
A wind wave can also scatter off a bound wave and change its level,
$i+\bk\leftrightarrow j+\mathbf p$. At linear order this adds
$W_{ij}(N_j-N_i)$ to $\dot N_i$. The normalization of the two bound wave
functions now cancels the volume $\Rs^3$ in the amplitude, so the
enhancement that sustains direct capture is missing and $W_{ij}\tr$
falls as $\xi^2$ (Appendix~\ref{app:exchange}). For every fixed initial
level, the linear outflow summed over all other bound states is also
$O(\xi^2)$ (Sec.~\smref{5}).

\heading{Growth versus damping}
The sign of $\mathcal G$ decides whether a change in the bound
occupation grows or decays. Stripping counts twice in
Eq.~\eqref{eq:main} because the wind can stimulate either outgoing wave.
In an isotropic wind, pairs with $Y=0$ are half as frequent as
perpendicular pairs, and the two rates cancel. A drift aligns the waves.
In the benchmark wind the two kinds of pairs are almost equally
frequent, and stripping is $1.92$ times as fast as stimulated capture.
More generally, take a wind that is spherical in its own rest frame,
positive on an interval of speeds and regular as assumed above. Any
nonzero drift relative to the host then gives strict damping in the
shallow limit (Appendix~\ref{app:directions}).

For other winds the sign depends on how speed and direction are
distributed jointly. We construct two winds with identical speed and
angular distributions but net rates of opposite sign
(Sec.~\smref{6}). The nine wind models of Sec.~\smref{4},
including the Galactic model SHM$^{++}$~\cite{Evans:2018bqy}, are all
damped.

\heading{Onset of growth at stronger binding}
The damping of the shallow limit carries over to stronger binding
[Fig.~\ref{fig:scaling}(c)]. At $\xi=1$ the direct $1s$ rate is still within
$4\%$ of its limit. Beyond that, stimulated capture changes little, but the
momentum $m\alpha$ needed for stripping reaches the tail of the
wind~\cite{Budker:2023sex,Bottaro:2026bh,Li:2026} and the damping weakens. For
the benchmark wind, the rate changes sign at $\xi\simeq5.83$
(Sec.~\smref{2}), whereas
Refs.~\cite{Budker:2023sex,Giffin:2026earth,GomezGomez:2026} expect
exponential growth from $\xi\simeq1$.
The net $1s$ decay of Ref.~\cite{Bottaro:2026bh} extends to $\xi\simeq6.9$ in
our units. It includes transfer to the second shell, which moves our zero to
$6.67$. The public
integrals of that work~\cite{Firsov:logs} give $5.84$ without this transfer and
$6.64$ with it, in good agreement. A positive direct rate does not
guarantee growth, however. At $\xi=6$ the direct $1s$ rate is positive,
yet exchange with $2s$ stabilizes the closed pair. Conversely, linear
exchange cannot make a finite set of levels grow if all their direct
rates are negative (Appendix~\ref{app:exchange}).

\heading{Closed box and steady wind}
Periodic-box simulations in Ref.~\cite{Budker:2023sex} show the central
density growing at $\xi=1.5$. We reproduce this growth
[Fig.~\ref{fig:box}(a)]. In a closed box, however, scattering off the Sun
also removes the mean momentum of the wind [Fig.~\ref{fig:box}(b)], and
the density rises clearly only after about three quarters of it is lost. The
damping relies on this momentum. Averaging the benchmark wind over angles at
$\xi=3$ changes $\Gd_{1s}\tr$ from $-2.358$ to $+0.534$ (Sec.~\smref{2}).
In a closed box at larger coupling, the wind keeps $81\%$ of its momentum over
the same $3\tr$ and the central density grows by only $12\%$.

When the wind is replenished, the central density stays constant at $\xi=1.5$
and $3$, and $N_{1s}$ agrees with its kinetic value. At $\xi=1.5$ its
fluctuations decay at $\Gd_{1s}\tr=-3.6^{+0.6}_{-1.1}$ ($95\%$ interval),
consistent with the predicted $-3.23$. At $\xi=3$ the rate is less certain.
The 32 replenished runs of Fig.~\ref{fig:box} give $-3.5^{+0.7}_{-1.1}$,
faster than the predicted $-2.36$, and all 64 replenished runs give
$-2.5^{+0.5}_{-1.3}$ (Sec.~\smref{3}). Reference~\cite{Bottaro:2026bh}
suggested that higher levels or higher-order processes might cause the
simulated growth. Our runs point instead to the loss of the wind.

\begin{figure}[t]
\centering
\includegraphics[width=\columnwidth]{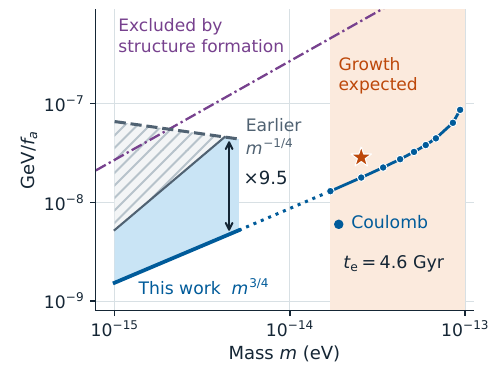}
\caption{Relaxation of the solar $1s$ state in 4.6 Gyr. In blue, the direct
relaxation time is shorter than the solar age, the earlier
estimate~\cite{Budker:2023sex} (dashed) is longer, and both the direct
rate scale and a bound on the differential wind shift are below one
tenth of the first excitation gap. Where hatched, at least one of
these two conditions fails and the comparison is only formal. The
arrow compares $1/f_a$ at $4.5\times10^{-15}$ eV. The dotted line
joins the shallow limit to Coulomb calculations (circles). The shaded band is
that of Fig.~\ref{fig:scaling}(c), $1\lesssim\xi<5.83$, where growth was
expected but the direct $1s$ rate is negative. Above the dash-dotted line,
structure formation excludes the coupling~\cite{Budker:2023sex}. The star
marks the density example.}
\label{fig:solar}
\end{figure}

\heading{Relaxation around the Sun}
For the benchmark wind with $v_0=240\,{\rm km/s}$, $\rdm=0.4\,{\rm
GeV/cm^3}$ and the axion coupling $g=-1/(8f_a^2)$, the kinetic time is
\[
 \tr\simeq9.06\,{\rm Gyr}\left(\frac{f_a}{10^8\,{\rm GeV}}\right)^{\!4}
 \left(\frac{m}{10^{-14}\,{\rm eV}}\right)^{\!3},
\]
and $\xi\simeq0.59\,(m/10^{-14}\,{\rm eV})$. For
relaxation within a given time, the earlier $\xi^{-4}\tr$ law requires
$f_a^{-1}\propto m^{-1/4}$. Equation~\eqref{eq:bench} reverses this
slope to $f_a^{-1}\propto m^{3/4}$, so lighter particles need a smaller
$1/f_a$ [Fig.~\ref{fig:solar}].

At $m=4.5\times10^{-15}$ eV, the $1/f_a$ needed for one relaxation time
in 4.6 Gyr is smaller than in the earlier estimate by a factor of $9.5$.
At both values, the direct rate scale and a bound on the differential
wind shift lie below a tenth of the first excitation gap
(Sec.~\smref{4}). The blue region and the star in Fig.~\ref{fig:solar}
satisfy the approximate bound from structure formation,
$f_a\gtrsim3.7\times10^6\,{\rm GeV}\,(10^{-14}\,{\rm
eV}/m)$~\cite{Budker:2023sex}. A cruder estimate for attractive coupling, about
ten times stronger~\cite{Budker:2023sex}, would remove the upper part of the
blue region but not its lower edge or the star.

\heading{Bound density at Earth}
Terrestrial searches probe the density of the solar halo at Earth's
orbit~\cite{Banerjee:2019epw,GNOME:2025solarhalo}. For an initially empty $1s$ state in a
steady wind, the direct channel gives
\begin{equation}
 \frac{\rho_{1s}(r,t)}{\rdm}=
 \frac{D}{\pi}e^{-2r/\Rs}\frac{e^{\Gd t}-1}{\Gd\tr},
 \qquad D=\frac{S\tr}{n\Rs^3}.
 \label{eq:solar}
\end{equation}
While the direct rate is negative, the density cannot exceed its plateau,
which does not depend on $f_a$. At $r=1$ AU this plateau is largest at
$m\simeq1.15\times10^{-14}$ eV, where it reaches only $1.3\times10^{-3}\rdm$
(Sec.~\smref{4}). For heavier particles the central plateau rises
steeply, from $0.64\,\rdm$ at $\xi=3$ to $23\,\rdm$ at $\xi=5.5$, but the state
shrinks at the same time. Where the direct rate becomes positive, at
$m\simeq9.9\times10^{-14}$ eV, $\Rs\simeq0.018$ AU and the $1s$ density at
Earth is negligible.

With exponential growth, Ref.~\cite{Giffin:2026earth} instead expects more
than $10\,\rdm$ at Earth for $f_a\simeq3.5\times10^7$ GeV. Such predictions
vary strongly with the coupling, because the exponent is proportional to
$f_a^{-4}$. At the star in Fig.~\ref{fig:solar} ($\xi=1.5$, $f_a=3.5\times10^7$
GeV), their prescription gives $0.16\,\rdm$, but $50\,\rdm$ at
$f_a=3\times10^7$ GeV. The direct channel gives $4\times10^{-5}\rdm$ in both
cases (Sec.~\smref{4}).

Excited states extend farther out. Predicting the total halo requires
the coupled populations, the wind history and perturbations such as
planetary ionization~\cite{Paranjape:2026recoh}.

\heading{Conclusion}
Fast waves can fill a weakly bound level efficiently because pairs
crossing at nearly right angles leave very little momentum behind. In
the shallow limit, each fixed level has the direct four-wave collision
kernel of a free mode at rest, and linear exchange with other levels
vanishes. The relaxation time is then set by the wind alone and does not
grow as $M^{-4}$. The sign of the net rate depends on the joint distribution
of speed and direction. For the benchmark wind it is negative, and the damping
extends well beyond weak binding. The damping limits the direct $1s$ density
at Earth to about $10^{-3}\rdm$,
independent of the coupling as long as the kinetic description holds. The growth seen in earlier simulations accompanies the
loss of the wind in a closed box and disappears when the wind is replenished.
Expectations for dark matter bound to the Sun that rely on this growth should
be revisited, with excited states included.

\begin{acknowledgments}
\interlinepenalty=10000
The author thanks Seung J. Lee for a careful reading of the manuscript and for helpful comments and suggestions.
The author is supported by KIAS Individual Grant No. PG103301 at the Korea Institute for Advanced Study. 
This work is supported by the Center for Advanced Computation at the Korea Institute for Advanced Study.
\end{acknowledgments}

\heading{Data availability}
Tables, projected histories, time series from the closed and
replenished boxes, reduced spectra, code and checksums accompany
this article as ancillary files. Full field snapshots and cached
bound states are excluded.
Reference~\cite{Firsov:logs} supplies the comparison data and code.

\begingroup
\interlinepenalty=10000
\heading{AI Use Disclosure}
The author used Claude Opus 5.5 (Anthropic) and Codex
(OpenAI, GPT-6) for coding, numerical analysis, figures
and manuscript preparation. The author takes full
responsibility for the content of this work.\par
\endgroup

\clearpage
\section*{End Matter}
\appendix
\setcounter{secnumdepth}{1}

\section{Direct capture at weak binding}
\label{app:limit}

Here we show that the rates in Eq.~\eqref{eq:kernel} approach those of a
free mode at rest.

\heading{Plane waves}
The overlap depends only on $\bq=\bk_1+\bk_2-\bk_3$. We
integrate over $\bq$, $\mathbf x=\bk_1-\bq$ and $\mathbf y=\bk_2-\bq$, with
unit Jacobian. Then
\begin{equation}
 m\Delta\omega=q^2/2+m|E_i|-\mathbf x\cdot\mathbf y ,
 \label{eq:shell}
\end{equation}
which at $\bq=0$ and $E_i=0$ gives the right angle of Eq.~\eqref{eq:right}.
As $\Rs\to\infty$ at fixed $m$, $v_0$ and $i$, the normalized weight
$|\tilde\phi_i|^2[dq]$, with
$\tilde\phi_i(\bq)=\int d^3r\,e^{-i\bq\cdot\mathbf r}\phi_i$,
concentrates at $\bq=0$. It remains to show that the integral over
$\mathbf x$ and $\mathbf y$ is bounded and is continuous at
$\bq=0$, $E_i=0$.

We integrate first over the component of $\mathbf y$ along $\mathbf x$,
which leaves a locally integrable factor $m/|\mathbf x|$. For capture,
$f_1$ cuts off large $|\mathbf x|$ and the integral of $f_2$ over a plane is
bounded. For stripping we exchange the roles of $\mathbf x$ and $\mathbf y$
and use the plane integral of $f_3$. The source contains one more bounded
factor. Because $f$ decays rapidly, these bounds are uniform in $\bq$ and
$E_i$, and dominated convergence gives the continuity. A spherical escape
cut does no harm, because its edge meets almost every limiting plane in a set
of zero area.

The energy delta function thus becomes $m\delta(\bk_1\cdot\bk_2)$. With
$f_{12}=f(\bk_1+\bk_2)$, a mode with occupation $N$ changes in kinetic time
at the rate
\begin{align}
 \mathcal C_0[N]={}&4\pi m g^2\tr\!\int[dk_1][dk_2]\,
 \delta(\bk_1\cdot\bk_2)\nonumber\\
 &{}\times\left[f_1f_2(f_{12}+N)-N(f_1+f_2)f_{12}\right].
 \label{eq:free}
\end{align}
The terms are the source, stimulated capture and stripping, whose two parts
are equal by symmetry. Substituting
$f(\bk)=(2\pi)^3 n(mv_0)^{-3}P(\bu)$ gives Eqs.~\eqref{eq:main} and
\eqref{eq:source}. The source is the mass injection rate of
Ref.~\cite{Budker:2023sex} over $m$.

\heading{Coulomb waves}
The host multiplies each plane wave by a normalization $C_K$ and a profile
$w$. In Bohr units, $\mathbf z=\mathbf r/\Rs$, $r_z=|\mathbf z|$,
$\Phi_i=\Rs^{3/2}\phi_i$ and $K=k\Rs$, the incoming wave is
$e^{i\bk\cdot\mathbf r}C_K w(\sigma)$ with
$\sigma=r_z-\hat{\bk}\cdot\mathbf z$ and
\begin{align}
 &|C_K|^2=\frac{2\pi/K}{1-e^{-2\pi/K}}\le 1+2\pi/K,\\
 &\sigma w''+(1-iK\sigma)w'+w=0,\quad w(0)=1 .
\end{align}
Fast waves have $|C_K|\to1$. For $w$, the identity
$(\sigma|w'|^2+|w|^2)'=-|w'|^2$ gives $|w|\le1$ and
$\sqrt\sigma|w'|\le1$. Integrating
$(\sigma e^{-iK\sigma}w')'=-e^{-iK\sigma}w$ directly gives $|w'|\le1$, and
by parts $K\sigma|w'|\le2+\sqrt{\sigma}$. Integrating $w'$ with
a split at $\sigma=1/K$ then shows that $w\to1$ locally uniformly as
$K\to\infty$. At a fixed distance in Bohr radii, fast waves thus become plane
waves.

The overlap must also fall off at large $\mathbf Q=\Rs\bq$. We define
$F_i=M_i/(\Rs^{3/2}C_{K_1}C_{K_2}C_{K_3}^*)$. Moving
$1-\nabla_{\mathbf z}^2$ from the factor $e^{i\mathbf Q\cdot\mathbf z}$ onto
$\Phi_i^*w_1w_2w_3^*$ gives $|F_i|\le c_i/(1+Q^2)$. This uses
$|\nabla w|\le2$, the integrable $1/r_z$ singularity of
$\Delta w=2(iK\sigma w'-w)/r_z$ and the exponential decay of the bound state.

Slow waves need care because $|C_K|^2$ grows as $1/K$ at small
$K$. Energy conservation gives $K_3\ge1/\nu$, which bounds $C_{K_3}$. For
the other two waves, the $1/u$ enhancement remains integrable
together with the Jacobian of the energy delta function, and speeds below $\delta$ contribute only
$O(\delta)$, uniformly in $\mathbf Q$ (Sec.~\smref{5}). The integrand in
$\mathbf Q$ is then bounded by a multiple of the integrable function
$(1+Q^2)^{-2}$, and the plane-wave limit follows. Parseval's identity then leaves only $\int d^3z\,\Phi_i^*\Phi_j=\delta_{ij}$. Every fixed level
enters with unit weight, and direct capture does not couple the states of a
degenerate shell. The error is $o(1)$ at fixed level, with
no uniform estimate for singular streams or joint limits.

\section{Origin of the apparent suppression}
\label{app:cut}
Reference~\cite{Budker:2023sex} treated the integral over momenta in Bohr
units as a constant. It in fact grows as the fourth power of its
cutoff $\Lambda$ until the wind distribution ends the growth near
$V=2\pi/\xi$. To see this, we set the Gaussian wind factors in its Eq.~(49)
(numbered as in arXiv:2306.12477v1) to $e^{-2}$, their value at small momenta,
and restore the overall azimuth. The gain minus twice
the single loss then has a common factor $-e^{-2}$. With
$p_3=\sqrt{p_1^2+p_2^2+1}$, $\mathbf P=\mathbf p_1+\mathbf p_2$ and
$F(x)=(1+x^2)^{-3}$, the remaining positive integral is
\begin{align}
 I(\Lambda)&=\int_{p_1,p_2<\Lambda}\! d^3p_1\,d^3p_2\,p_3
 \int\frac{d\Omega_3}{(1+|\mathbf P-\mathbf p_3|^2)^4}
 \nonumber\\
 &=\frac{8\pi^3}{3}\int_0^\Lambda\!\!\int_0^\Lambda\! dp_1dp_2\,
 p_1p_2\,J(p_1,p_2),\\
 J(p_1,p_2)&=\int_{|p_1-p_2|}^{p_1+p_2}\!dP\,[F(P-p_3)-F(P+p_3)] .
\end{align}
The peak at $P=p_3$ is the resonance. For fixed positive $p_1/\Lambda$ and
$p_2/\Lambda$ it moves away from both endpoints as $\Lambda$ grows, so $J$
approaches $\int F\,dx=3\pi/8$, which is also its upper bound. Hence
$I(\Lambda)\sim(\pi^4/4)\Lambda^4$. At $\Lambda=4,8,16$ we obtain
$I=5.87\times10^3$, $9.85\times10^4$ and $1.59\times10^6$. With the wind factors retained, raising
$\Lambda$ from $0.74V$ to $1.69V$ supplies about 80\% of the signed result at all three
bindings in Fig.~\ref{fig:scaling}(a). A calculation at fixed momenta misses
this region as $\xi\to0$.

Equation~(50) of Ref.~\cite{Budker:2023sex} with $A=0.21$ gives
$\te/\tr\simeq11.43\,\xi^{-4}$. Its Eqs.~(105) and (107) estimate
$S_{2s}/S_{1s}\simeq1/8$ and $W_{1s,2s}\tr\simeq0.04\,\xi^4$. We find
equal sources in the limit, and transfer that falls only as $\xi^2$
(Appendix~\ref{app:exchange}).

\section{Transfer between bound levels}
\label{app:exchange}

\heading{Weak-binding limit}
In the process $i+\bk\leftrightarrow j+\mathbf p$ the waves can be paired
in two ways, which gives the amplitude $2gK_{ji}$ with
$K_{ji}=\int d^3r\,\phi_j^*\phi_i\psi_{\bk}\psi_{\mathbf p}^*$.
The two sides are distinct, so there is no symmetry factor and
\begin{align}
 W_{ij}&=4g^2\int[dk][dp]\,f(\bk)f(\mathbf p)|K_{ji}|^2
 \nonumber\\
 &\hspace{12mm}\times 2\pi\delta(E_i+\omega_k-E_j-\omega_p).
 \label{eq:trans}
\end{align}
The reverse process gives $W_{ij}=W_{ji}$, so linear transfer conserves the
summed occupation. Now let $\mathbf Q=\Rs(\bk-\mathbf p)$. At fixed $Q>0$,
energy conservation sets the wind velocity along $\mathbf Q$ to
$\eta Q/2+(E_j-E_i)/(mv_0^2\eta Q)=O(\eta)$. Only waves moving perpendicular
to $\mathbf Q$ remain in the limit. For continuous $P$ the overlap bounds of
Sec.~\smref{5} give
\begin{align}
 \lim_{\eta\to0}\frac{W_{ij}\tr}{\eta^2}
 &=8\pi\int\frac{d^3Q}{Q}
 |\langle j|e^{i\mathbf Q\cdot\mathbf z}|i\rangle|^2
 \nonumber\\
 &\qquad\times\int_{\bu\cdot\hat{\mathbf Q}=0}d^2u\,P(\bu)^2 .
 \label{eq:wlim}
\end{align}
For $i\ne j$ the form factor vanishes at $Q=0$ because the two states are
orthogonal. For $1s\to2s$ its square is $32Q^4/(Q^2+9/4)^6$. At $b=1$ the
plane integral is
$e^{-2(\hat{\mathbf Q}\cdot\hat{\mathbf z})^2}/(2\pi^2)$, which gives
$W_{1s,2s}\tr/\xi^2\to0.01135$.

\heading{Stability of coupled levels}
Transfer can stabilize a level whose direct rate is positive. For the closed
pair of $1s$ and $2s$ we write $\Gamma_a=\Gd_{1s}$, $\Gamma_b=\Gd_{2s}$ and
$W=W_{1s,2s}$. The eigenvalues are
\begin{equation}
 \lambda_\pm=\frac{\Gamma_a+\Gamma_b}{2}-W\pm
 \sqrt{W^2+\frac{(\Gamma_a-\Gamma_b)^2}{4}} .
\end{equation}
At $\xi=6$, $\Gamma_a>0$ but $\lambda_\pm\tr=-0.125,-2.739$
(Sec.~\smref{2}). Perturbations decay, but the sources still fill empty states.

Conversely, transfer cannot destabilize a fixed finite set $B$ of $d$ states
whose direct rates are all negative. We write
$\dot{\mathbf N}=\mathbf S+L_B\mathbf N$ with
$\tr L_B=\mathrm{diag}(g_i)-\mathcal L_B$, where $\mathcal L_B$ describes
transfer within the set. Without transfer out of the set $g_i=\tr\Gd_i$, and
with it
$g_i=\tr(\Gd_i-\sum_{j\notin B}W_{ij})$. The quadratic form of
$\mathcal L_B$ is $\sum_{i,j\in B,\,i<j}\tr W_{ij}(v_i-v_j)^2\ge0$, so
transfer cannot raise the largest eigenvalue above the largest $g_i$. A constant vector gives the lower bound in
\begin{equation}
 d^{-1}\sum_{i\in B}g_i\le\tr\lambda_{\max}(L_B)
 \le\max_{i\in B}g_i .
\end{equation}
At weak binding both bounds approach $\mathcal G$. With equal $g_i$
and sources, initially empty states fill equally.

Levels outside the set can still feed it, and large
occupations can require nonlinear terms. A nonspherical mean field can mix
$2s$ and $2p_0$ already at order $g$. One then has to diagonalize within the
shell or keep the coherences.

\newpage 
\section{Drift and the sign of the net rate}
\label{app:directions}

\heading{Why drift damps}
In an isotropic wind the opening angle of two waves with speeds $a$ and $d$
has a uniform cosine, so the density of $X$ at zero is $1/(2ad)$. The density
of $Y$ at zero is the same, but $Y=0$ requires $u_2<u_3$, which holds for half
of the pairs. Hence $p_Y(0)=p_X(0)/2$ and $\mathcal G=0$. A positive source
then fills the level linearly, to leading order and over finite kinetic times.

Now let a spherical wind drift past the host. In its rest frame the free mode
has squared speed $e=b^2>0$. For two wind waves with squared speeds
$x\ge y>0$, the angular integral gives a third squared speed $z$ the weight
$W(z)=\sqrt{\max(0,\min(e,x,y,z))/e}$. The net rate integrates over $x$ and
$y$, with nonnegative weight, the kernel~\cite{Escobedo:2015} (Sec.~\smref{6})
\begin{equation}
 W(x+y-e)-W(e+x-y)-W(e+y-x) .
\end{equation}
The first term is the gain. The first loss attains the maximum of $W$ and is
thus never smaller. The second loss is positive near $x=y$. Any wind
positive on an interval of speeds is thus strictly damped, whatever its radial
slope.

\heading{Drifting Maxwellian}
For Eq.~\eqref{eq:max} we can evaluate both densities, $A(b)=p_X(0)$ and
$B(b)=p_Y(0)$. We fix one velocity, $\bu_1$ for capture and $\bu_2$ for
stripping, with length $r>0$ and polar cosine $-1\le\mu\le1$. Only the
component of the other velocity along it then matters, and it is Gaussian. With $d\lambda=(2r/\pi)e^{-r^2-b^2+2br\mu}dr\,d\mu$,
\begin{align}
 \binom{A}{B}
 &=\int d\lambda
 \binom{e^{-b^2\mu^2}}{e^{-(r-b\mu)^2}} , \label{eq:ABint}
\end{align}
and, with limits understood at $b=0$,
\begin{align}
 A(b)&=e^{-b^2}\left[\frac{(b^2+1/2)\erf b}{b\sqrt\pi}
                 +\frac{e^{-b^2}}{\pi}\right],\\
 B(b)&=\frac{\sqrt2\,\erf(\sqrt2 b)-e^{-b^2}\erf b}
                {2b\sqrt\pi}.
\end{align}
The net rate has the sign of $H=\sqrt\pi b(A-2B)$ for $b>0$. Since $H(0)=0$
and
\begin{equation}
 H'=-\frac{2b^2 e^{-2b^2}}{\sqrt\pi}
       -b(2b^2+1)e^{-b^2}\erf b
\end{equation}
is negative for $b>0$, every nonzero drift gives damping.

The source also requires the occupation of the outgoing wave. Averaged over
the plane $\bu_2\perp\bu_1$, $f_3/f(\mathbf0)$ is $\exp[b^2-(r-b\mu)^2]/2$.
Multiplying the first integrand in Eq.~\eqref{eq:ABint} by this factor and
rescaling $r$ gives $S\tr/f(\mathbf0)=\pi e^{2b^2}A(\sqrt2 b)$.
At $b=1$ this is $3.126$, and dividing by $|\mathcal G|=3.534$ gives
$\Neq\simeq0.885f(\mathbf0)$. In Bohr units, $S\tr/(n\Rs^3)=0.20653\,\xi^3$
and $\Neq/(n\Rs^3)=0.05844\,\xi^3$ to leading order. The absolute occupation
stays finite because $\xi^3\Rs^3=[2\pi/(mv_0)]^3$ does not depend on $M$.

\clearpage
\onecolumngrid
\setcounter{equation}{0}
\setcounter{figure}{0}
\setcounter{table}{0}
\renewcommand{\theequation}{S\arabic{equation}}
\renewcommand{\thefigure}{S\arabic{figure}}
\renewcommand{\thetable}{S\arabic{table}}
\renewcommand{\theHequation}{supp.\arabic{equation}}
\renewcommand{\theHfigure}{supp.\arabic{figure}}
\renewcommand{\theHtable}{supp.\arabic{table}}

\phantomsection\label{sm:start}
\pdfbookmark[0]{Supplemental Material}{supplement}
\begin{center}
  {\large\bfseries Supplemental Material}
\end{center}
\noindent
Section~\smref{1} gives the Born rates in Fig.~\ref{fig:scaling} of the Letter and \smref{2} the
Coulomb rates used in Figs.~\ref{fig:scaling}(c) and \ref{fig:solar} and Appendix~\ref{app:exchange}. Section~\smref{3} describes the field simulations and \smref{4} the wind models and solar calculation. Section~\smref{5}
completes the proof of the shallow limits, and \smref{6} derives the sign
rules and constructs two winds that differ only in how speed and direction
are correlated. The ancillary files contain the
data, scripts and checksums. Its guide maps each figure and table to
its inputs and lists the quadrature settings not given here.

\phantomsection\pdfbookmark[1]{S1. Resolving the resonance at finite binding}{smsec1}
\section*{S1. Resolving the resonance at finite binding}
\label{sec:sm1}
We use $\hbar=m=\Rs=1$ unless stated otherwise.
Let $V=mv_0\Rs=2\pi/\xi$, $s=V/\sqrt2$ and $p(\bk)=f(\bk)/n$,
with $\int d^3k\,p/(2\pi)^3=1$. For the drifting benchmark,
$p(\bk)=B_V(k)e^{2k_z/V}$, where $B_V(k)=(4\pi)^{3/2}V^{-3}e^{-1-k^2/V^2}$.
We write $\sincH(z)=\sinh(z)/z$.
Define $G_j=\Gamma_j\tr$ for stimulated capture and stripping,
$G=\Gd\tr=G_1-G_2$ and $D=S\tr/(n\Rs^3)$. Here $n$ is the number
density and $\nu$ the principal quantum number. The shallow limit of $G$ is
$\mathcal G$ in the Letter. Equation numbers for Ref.~\cite{Budker:2023sex}
refer to arXiv:2306.12477v1.

\paragraph*{Angular integration.}
For plane waves and a ground state, $|M|^2=64\pi/(1+|\bk_1+\bk_2-\bk_3|^2)^4$.
Set $a=k_1$, $b=k_2$, $c=k_3=\sqrt{a^2+b^2+1}$ and $F(x)=(1+x^2)^{-3}$.
The angular integral over the unweighted line of magnitude $h$ gives a
factor proportional to $F(P-h)-F(P+h)$.
The two weighted lines have magnitudes $d,e$. Let $P$ denote the
magnitude of their sum for capture and of their difference for stripping.
Averaging the drift exponential over a common rotation gives
\begin{align}
 J_\pm(d,e;h)&=\int_{|d-e|}^{d+e}dP\,[F(P-h)-F(P+h)]\sincH(2Q_\pm/V),
 \quad Q_+=P,\qquad Q_-=\sqrt{2d^2+2e^2-P^2},\\
 G_{\rm B}&=\frac{4V^2}{3\pi^4}\int_0^\infty da\,db\,ab
 \left[B_V(a)B_V(b)J_+(a,b;c)-2B_V(b)B_V(c)J_-(b,c;a)\right].
 \label{sm:eq:born}
\end{align}
This is Eq.~(49) of Ref.~\cite{Budker:2023sex} with all wind factors retained.
We combine gain and loss on the same nodes. For the drifting wind we
change variables separately to $\arctan(P\mp h)$ in the two terms.
We integrate over $0<b<a<7V$ after symmetrizing, using Gauss--Legendre
nodes in $a$ and $b/a$. Increasing the orders from $72^2\times36$ to
$128^2\times60$ changes the entries in Table~\ref{sm:tab:born} by less than
$10^{-6}$.

\begin{table}[ht]
\caption{Ground-state Born coefficients for the drifting wind. Combining
gain and loss on the same nodes resolves their difference.}
\label{sm:tab:born}
\begin{ruledtabular}
\begin{tabular}{lrrrrrrrrr}
$\xi$ & 0.05&0.1&0.2&0.3&0.5&0.7&1&2&3\\\hline
$G_1$&3.8383&3.8386&3.8399&3.8418&3.8477&3.8557&3.8696&3.9029&3.8669\\
$G_2$&7.3720&7.3710&7.3668&7.3596&7.3362&7.2998&7.2190&6.7083&5.8692\\
$G$&$-3.5337$&$-3.5323$&$-3.5269$&$-3.5178$&$-3.4885$&$-3.4442$
  &$-3.3494$&$-2.8054$&$-2.0022$
\end{tabular}
\end{ruledtabular}
\end{table}

Figure~\ref{fig:scaling}(a) of the Letter restricts Eq.~\eqref{sm:eq:born} to $a,b<\Lambda$
and divides by the full rate. Raising the orders from $44^2\times24$ to
$72^2\times36$ changes this ratio by less than $6\times10^{-8}$.

\paragraph*{Independent momentum-transfer calculation.}
For this calculation only, measure momenta in units of $mv_0$.
Fix the transfer $\bq=\bu_1+\bu_2-\bu_3$, put
$\mathbf x=\bu_1-\bq$, $\mathbf y=\bu_2-\bq$, $d=|\bq-\hat{\mathbf z}|$
and $h=[q^2+[\xi/(2\pi\nu)]^2]/2$. The shell is $\mathbf x\cdot\mathbf y=h$.
In the gain integral take $t=|\mathbf x-\mathbf y|/\sqrt2$,
$u=|\mathbf x+\mathbf y|/\sqrt2=\sqrt{t^2+2h}$ and $z=2\sqrt{2}\,d\,u$.
In the loss integral take $t=|\mathbf x|/\sqrt2$ and integrate the component
of $(\mathbf x+2\mathbf y)/\sqrt2$ along $\mathbf x$. Here $\mu$ is
the angle cosine of $\mathbf x$ with $\hat{\mathbf z}-\bq$.
Before averaging over the normalized bound momentum measure, the three kernels are
\begin{align}
 G_1(\bq)&=64\int_0^\infty dt\,t^2u\,e^{-t^2-u^2-2d^2}\sincH(z),\\
 G_2(\bq)&=16\int_0^\infty dt\,t\,e^{-t^2}\int_{-1}^1d\mu\,
                 e^{-(t+h/t-\sqrt2 d\mu)^2},\\
 S(\bq)\tr/f_{\rm peak}&=64\int_0^\infty dt\,t^2u\,e^{-t^2-3u^2-3d^2}\sincH(2z),
 \qquad f_{\rm peak}=f(mv_0\hat{\mathbf z}).
\end{align}
For $1s$ the bound momentum measure is proportional to
$x^2dx\,d\mu_q/(1+x^2)^4$, where $x=2\pi q/\xi$ and $\mu_q$ is the polar
cosine of $\bq$. The averages reproduce $G_1$ and $G_2$ in
Table~\ref{sm:tab:born} to within $3\times10^{-6}$.

\phantomsection\pdfbookmark[1]{S2. Coulomb rates and the closed two-state model}{smsec2}
\section*{S2. Coulomb rates and the closed two-state model}
\label{sec:sm2}
\paragraph*{Continuum basis.}
We expand the wind in eigenmodes of the attractive point-mass Hamiltonian.
All three continuum labels refer to incoming asymptotes. In this basis
the bath covariance is diagonal with occupations $f(\bk)$. Relabeling
only the final continuum wave by its outgoing asymptote while keeping
the same diagonal anisotropic covariance would change the bath.
The unit-amplitude incoming solution is
\begin{equation}
 \psi^{(+)}_{\bk}(\mathbf r)=e^{\pi/(2k)}\Gamma(1-i/k)e^{i\bk\cdot\mathbf r}\,
 {}_1F_1(i/k;1;i\zeta),\qquad \zeta=kr-\bk\cdot\mathbf r .
\end{equation}
After eliminating $k_3=c$ the common measure for $(G_1,G_2,G,D)$ is
\begin{equation}
 \frac{2V^2}{\pi^4(4\pi)^4}da\,db\,a^2b^2c\,d\Omega_1d\Omega_2d\Omega_3\,|M|^2
\end{equation}
with weights $p_1p_2$, $(p_1+p_2)p_3$, their difference, and $p_1p_2p_3$,
respectively. The two contractions of a contact vertex give $2g$ in
amplitude. Summing over ordered continuum pairs with the same role requires
a factor $1/2$ in the rate. For exchange the two sides are distinct and
the prefactor is $4g^2$.

\paragraph*{Direct rates of an \texorpdfstring{$s$}{s} state.}
In Bohr units set $c^2=a^2+b^2+\nu^{-2}$ and put $\bk_2$ on the polar
axis. Keep its Kummer wave unexpanded and project the other two waves
onto Legendre polynomials,
$C_\ell(k,r)=\frac12\int_{-1}^1dt\,P_\ell(t)\psi^{(+)}_k(r,t)$,
where $t$ is the angle cosine relative to the incident direction. Let
$A_{\ell m}(t)=\sqrt{4\pi}\,Y_{\ell m}(\arccos t,0)$.
For radial wave function $R_{\nu0}$ normalized with measure $r^2dr$,
the addition theorem gives
\begin{align}
 T^m_{\ell j}
 &=\int_0^\infty dr\,r^2 R_{\nu0}(r)C_\ell(a,r)C_j^*(c,r)
 \int_{-1}^1\frac{dt}{2}\, A_{\ell m}(t)A_{jm}(t)\psi_b^{(+)}(r,t),\\
 M/\sqrt{4\pi}
 &=\sum_{m,\ell,j}T^m_{\ell j}A_{\ell m}(\mu_1)A_{jm}(\mu_3)
 e^{im(\varphi_1-\varphi_3)} .
\end{align}
Here $\mu_i,\varphi_i$ specify the direction of leg $i$ about the polar
axis. Average the two wind factors over the orientation of the pair,
then integrate the unweighted direction by orthogonality. Define
\begin{equation}
 \mathcal A(d,h,T)=B_V(d)B_V(h)\int_{-1}^1\frac{dt}{2}\,
 \sincH\!\left(2\sqrt{d^2+h^2+2dht}/V\right)
 \sum_{m,j}\left|\sum_\ell A_{\ell m}(t)T^m_{\ell j}\right|^2 .
\end{equation}
For $G_1$ integrate $\mathcal A(a,b,T)$ with measure
$2V^2 a^2 b^2 c\,da\,db/\pi^4$. For $G_2$ integrate
$2\mathcal A(c,b,T^{\mathsf T})$ on the same full square.
The transpose exchanges the two angular indices at fixed $m$.

The source contains all three wind factors, so no direction can be
integrated by orthogonality. We evaluate $M$ from the same
$T^m_{\ell j}$ on a grid in $\mu_1,\mu_3$ and $\varphi_1-\varphi_3$. Averaging the
wind factors over a common rotation gives
$B_V(a)B_V(b)B_V(c)\sincH(2|\bk_1+\bk_2+\bk_3|/V)$.

\begin{table}[ht]
\caption{Coulomb coefficients in the drifting wind. Rows through $\xi=5.5$
enter Figs.~\ref{fig:scaling}(c) and \ref{fig:solar} of the Letter, and those at $\xi=6$ the two-state example.
Between two quadrature grids the rates change by less than
$10^{-4}$ for $1s$ and $2\times10^{-3}$ for $2s$. This difference alone
cannot bound all systematic errors.}
\label{sm:tab:coul}
\begin{ruledtabular}
\begin{tabular}{rlrrrr}
$\xi$ & State & $G_1$ & $G_2$ & $G$ & $D$\\\hline
1 & $1s$ & 3.8366 & 7.2372 & $-3.4007$ & 0.2024\\
1.5 & $1s$ & 3.8428 & 7.0716 & $-3.2288$ & 0.6672\\
2 & $1s$ & 3.8574 & 6.8491 & $-2.9917$ & 1.5323\\
2.5 & $1s$ & 3.8801 & 6.5780 & $-2.6980$ & 2.8783\\
3 & $1s$ & 3.9096 & 6.2672 & $-2.3576$ & 4.7498\\
3.5 & $1s$ & 3.9441 & 5.9250 & $-1.9808$ & 7.1533\\
4 & $1s$ & 3.9820 & 5.5591 & $-1.5771$ & 10.057\\
5 & $1s$ & 4.0616 & 4.7847 & $-0.7231$ & 17.057\\
5.5 & $1s$ & 4.1010 & 4.3888 & $-0.2879$ & 20.924\\
6 & $1s$ & 4.1390 & 3.9948 & $+0.1442$ & ---\\
6 & $2s$ & 3.9238 & 6.3218 & $-2.3980$ & ---\\
\end{tabular}
\end{ruledtabular}
\end{table}

Table~\ref{sm:tab:coul} uses 22 nodes per momentum for $\xi\ge2.5$,
increasing to 32 at $\xi=1$ to resolve the narrowing resonance, and
partial waves up to $\ell=127$. Plane waves reproduce the Born values
$G_{1s}=0.46900$ at $\xi=6$ and $D=4.79186$ at $\xi=3$. The latter
follows independently from the source integral of Sec.~\smref{1}. A separate
Monte Carlo evaluation of the overlap on a spatial grid agrees with
every $1s$ entry for $G$ within two standard errors. For the angular
average of the drifting wind at $\xi=3$ this method and an independent
partial-wave code both give $G=0.5344$.

As an external check we convert the logged matrix elements of
Ref.~\cite{Firsov:logs} using the multiplicities in Eqs.~(38) and (40)
of Ref.~\cite{Bottaro:2026bh} (arXiv:2611.23384v1). At
$\xi=1.9\pi$ they give $G_{1s}=0.113$, with a logged integration error of
about $0.020$. The present method gives $0.118$.

\paragraph*{Sign change of the \texorpdfstring{$1s$}{1s} rate.}
The direct coefficient is $G_{1s}=-0.0106$ at $\xi=5.82$ and $+0.0153$ at
$5.85$. Linear interpolation gives a zero at $\xi\simeq5.83$. Subtracting
the linear outflow $W_{1s,2s}+\sum_m W_{1s,2p_m}$ to the second shell,
computed below, gives $-0.0048$ at $\xi=6.66$ and $+0.0096$ at $6.68$,
in kinetic units, and hence a zero near $6.67$. Two quadrature grids give the same zeros to
within $10^{-4}$. Figure 4 of Ref.~\cite{Bottaro:2026bh} shows the net rate including
this outflow, with a transition at $\alpha/v_0\simeq1.1$, or
$\xi\simeq6.9$. Converting the integrals of Ref.~\cite{Firsov:logs} at
$\alpha/v_0=0.925,0.95,1,1.03,1.06$ and interpolating linearly, we obtain
$5.84$ for the direct zero and $6.64$ with the outflow. Neither zero is an
eigenvalue condition for the coupled levels.

\paragraph*{Exchange and stability.}
For $1s\to2s$ in Eq.~\eqref{eq:trans} of the Letter let $b=|\mathbf p|$,
$a=\sqrt{b^2+3/4}$, $\mu=\hat{\mathbf k}\cdot\hat{\mathbf p}$
and $z=2\sqrt{a^2+b^2+2ab\mu}/V$.
After averaging over the orientation of the pair,
\begin{align}
 K&=\sum_\ell(2\ell+1)P_\ell(\mu)\int dr\,r^2
 \frac{(2-r)e^{-3r/2}}{\sqrt2}\,C_\ell(a,r)C_\ell^*(b,r),\\
 W\tr&=\frac{64}{V^4}\int db\,b^2a\int_{-1}^{1}d\mu\,
 e^{-2-(a^2+b^2)/V^2}\sincH(z)|K|^2 .
 \label{sm:eq:exchange}
\end{align}
Two grids both give $W_{1s,2s}\tr=0.305015$ at $\xi=6$, as does a
calculation that leaves one continuum wave unexpanded. With plane waves
the projection gives $0.142002$, in agreement with the analytic form factor
$K=4\sqrt2 q^2/(q^2+9/4)^3$ for $q=|\bk-\mathbf p|$.
Combining $W_{1s,2s}$ with the two direct rates at $\xi=6$ in
Table~\ref{sm:tab:coul} gives $\lambda_\pm\tr=-0.125,-2.739$ in
Appendix~\ref{app:exchange}. Perturbations of the closed pair thus decay despite the
positive direct $1s$ response. Transfer to $2p$ is excluded from this
two-state model.

For each $2p$ state we replace the bound-state product in the overlap by
$R_{10}R_{21}Y_{1m}$ with $R_{21}=re^{-r/2}/\sqrt{24}$, keep one continuum wave
unexpanded on the polar axis, and average the wind factors over the orientation
of the pair as in Eq.~\eqref{sm:eq:exchange}. At $\xi=6.66$ this gives
$\sum_mW_{1s,2p_m}\tr=0.3595$, compared with $W_{1s,2s}\tr=0.3457$.

\phantomsection\pdfbookmark[1]{S3. Field simulations}{smsec3}
\section*{S3. Field simulations}
\label{sec:sm3}
We use two sets of simulations. The first follows the refilling of an
empty ground state at weak binding. The second compares a closed box with
a replenished one at $\xi=1.5$ and $3$, where Ref.~\cite{Budker:2023sex}
reports growth.

\paragraph*{Refilling at weak binding.}
We evolve the Gross--Pitaevskii equation by Strang splitting in a
periodic cube with $L=11.6$ and $n=1$. Each kinetic step includes a
spherical filter $k\le K_f$. The external potential is
\begin{equation}
 U(r)=-\frac{1-\tanh[(r-r_w)/0.5]}{2\sqrt{r^2+\epsilon^2}},
 \qquad r_w=4.5,\quad\epsilon=0.1 .
\end{equation}
Imaginary-time propagation gives a filtered ground state with
$E_1\simeq-0.47250$. The initial Fourier coefficients are independent
circular complex Gaussian variates of variance proportional to
$e^{-|\bk-V\hat{\mathbf z}|^2/(2s^2)}$ within $|\bk-V\hat{\mathbf z}|<3s$
and $k\le K_f$, and zero elsewhere. We normalize each field to unit
mean density, evolve with $g=0$ for a time $t_w$, subtract its ground-state
projection, then switch on $g=\geff V^2>0$. Here $\tr=1/(\geff^2 V^2)$.
We record the complex projection $c$ onto the ground state for $2\tr$, or less
at the two weakest couplings in Table~\ref{sm:tab:weak}.
With $g=0$ throughout, the largest occupation stays
below $2.5\times10^{-6}$ of the reference plateau.

\begin{table}[ht]
\caption{Discretization and kinetic reference. Time is in units $m\Rs^2$
and momentum in units $1/\Rs$. Subscript B denotes the Born calculation
with the simulation cuts. The occupation unit is $n\Rs^3$. Parentheses give
Monte Carlo errors in the last digits. For $G_{\rm B}$ we conservatively add the gain and loss
errors.
$N_{\rm B}=D_{\rm B}/|G_{\rm B}|$ uses correlated estimates.}
\label{sm:tab:set}
\begin{ruledtabular}
\begin{tabular}{rrrrrrrrr}
$\xi$& Grid & $K_f$ & $\Delta t$ & $t_w$ & $G_{\rm B}$ &
 $D_{\rm B}$ & $N_{\rm B}$ & $|E_1|\tr$ at $\geff=0.05$\\\hline
0.3 & $384^3$ &93.333&0.00073469&0.6429&$-3.742(34)$&0.006095(27)&0.00163
  &0.431\\
0.4 & $280^3$ &70&0.0013061&0.8571&$-3.738(29)$&0.014441(57)&0.00386&0.766\\
0.5 & $224^3$ &56&0.0020408&1.0714&$-3.721(24)$&0.02820(10)&0.00758&1.197\\
0.7 & $160^3$ &40&0.004&1.5&$-3.672(22)$&0.07729(24)&0.02105&2.346
\end{tabular}
\end{ruledtabular}
\end{table}

The Born reference in Table~\ref{sm:tab:set} applies the simulation cuts to
the wind and to the outgoing wave and uses the
filtered ground state. It retains continuous momenta and $E_1=-1/2$ in the
energy delta function, so it describes neither the discrete spectrum
nor the evolution of the wind. At $\geff=0.025$, the values of
$|E_1|\tr/|G_{\rm B}|$ are only $0.46$ and $2.56$ at $\xi=0.3$ and
$0.7$, respectively. At $\geff=0.05$ they are $0.115$ and $0.639$.
The ground state is therefore poorly resolved in some of these runs.

\begin{figure}[ht]
\centering
\includegraphics[width=4.9in]{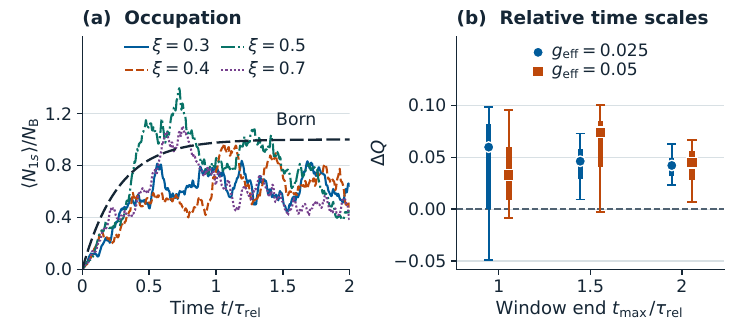}
\caption{Finite-volume field test.
(a) Mean $1s$ occupation for 16 runs per $\xi$ at $\geff=0.05$,
in units of the matched Born plateau $N_{\rm B}$. The long dashed
curve is $1-\exp(-3.70t/\tr)$.
(b) Fits to the mean histories at $\xi=0.3,0.7$. Positive $\Delta Q$
favors a common time. Thick and thin bars span the central 68\% and
95\% of whole-history resamples.}
\label{sm:fig:fields}
\end{figure}

\paragraph*{Joint comparison of shapes.}
Let $y_j$ be the mean squared modulus of the complex ground-state
projection at $\xi_j=0.3,0.7$. For $x=t/\tr$, $F_T=1-e^{-x/T}$ and
$(T_1,T_2)=(rT,T)$, define
\begin{equation}
 Q(r)=\min_{T,A_1,A_2>0}
 \sum_{j=1}^2\frac{\|y_j-A_j F_{T_j}\|^2}{\|y_j\|^2}.
 \label{sm:eq:profile}
\end{equation}
Each norm sums over the recorded times in the window.
With $r_4=(7/3)^4$, the statistic
$\Delta Q=Q(r_4)-Q(1)$ compares the shapes predicted for the two
endpoint time ratios. Positive values favor a common time.
Both fits allow the overall time to vary. The intervals in
Fig.~\ref{sm:fig:fields}(b) come from 5000 resamples of complete histories, with
16 runs per endpoint except for eight at $\xi=0.3$, $\geff=0.025$.

\paragraph*{Interpretation.}
Through $\tr$ both 95\% intervals include zero. Through $1.5\tr$ the
interval at $\geff=0.05$ still does. Through $2\tr$ both exclude it,
with $\Delta Q=0.0420\,[0.0235,0.0631]$ at $\geff=0.025$ and
$0.0449\,[0.0070,0.0668]$ at 0.05. The intervals measure realization
scatter alone. The fits test relative times and do not determine the
maintained-bath rate.

The spectrum evolves substantially. In four additional runs at
$(\xi,\geff)=(0.7,0.05)$, the fraction of total field power at
$|\bk-V\hat{\mathbf z}|<s$ rises from $20.4\%$ to $47.1\%$ by
$2\tr$. At the same parameters halving the step changes the mean
occupation for $t/\tr\ge0.6$ from $0.643$ to $0.637$ in units of
$N_{\rm B}$ (16 runs). Increasing $L$ to 17.4 and 23.2 at the original
step and mesh spacing gives $0.644$ and $0.891$ (eight runs each).
Volume convergence remains unestablished.

\paragraph*{Filling at weaker coupling.}
The runs above do not show whether the $\xi^{-4}$ law appears once the
ground state is well resolved in energy. We therefore vary the coupling at
$\xi=0.7$ (Table~\ref{sm:tab:weak}). For each run we divide $|c|^2$, the squared
projection onto the ground state, by the kinetic growth curve
$N_{\rm B}(1-e^{G_{\rm B}t/\tr})$ and average over nine equally spaced times in
$0.05\le t/\tr\le0.25$. At $\geff=0.005$, where the runs end at $0.15\tr$, we use
six times up to that point. At $\geff=0.01$ the product $|E_1|\tr$ exceeds
$|G_{\rm B}|$ by a factor of $16$, and the early occupation is
$0.89\,[0.60,1.20]$ times the kinetic value. The source in Eq.~(106) of
Ref.~\cite{Budker:2023sex} would make it about $160$ times smaller. The ratio
decreases at larger coupling, where the rates of order $g^2$ are less accurate.
Between $0.6\tr$ and $2\tr$ the occupation is $0.63$ to $0.75$ times $N_{\rm B}$ at
every coupling for which the runs extend that far. An $e$-folding time of
$11.43\,\xi^{-4}\tr\simeq48\tr$ with the same plateau would give $0.03$.

At $\geff\le0.01$ these runs test the source and not the damping rate. All
couplings start from the same waves, so the rows of Table~\ref{sm:tab:weak} are
not independent. At $\geff=0.005$ the window also exceeds the time
$4\pi/(2\pi/L)^2\simeq43$ needed to resolve the levels of the box.

\begin{table}[ht]
\caption{Filling of an empty ground state at $\xi=0.7$. The early
occupation is relative to the kinetic growth curve, and the late occupation is
averaged over $0.6\le t/\tr\le2$. Brackets give 95\% intervals from resampling
runs. The Born reference has $G_{\rm B}=-3.67$.}
\label{sm:tab:weak}
\begin{ruledtabular}
\begin{tabular}{rrrrr}
$\geff$ & Runs & $|E_1|\tr$ & Early occupation & Late occupation$/N_{\rm B}$\\\hline
0.005 & 6 & 235 & 1.00 [0.55, 1.50] & ---\\
0.01 & 16 & 59 & 0.89 [0.60, 1.20] & ---\\
0.0177 & 16 & 19 & 0.74 [0.55, 0.94] & 0.67 [0.49, 0.91]\\
0.025 & 16 & 9.4 & 0.76 [0.54, 0.99] & 0.63 [0.50, 0.77]\\
0.035 & 16 & 4.8 & 0.67 [0.46, 0.92] & 0.75 [0.57, 0.96]\\
0.05 & 16 & 2.3 & 0.62 [0.42, 0.85] & 0.64 [0.48, 0.81]\\
0.07 & 16 & 1.2 & 0.45 [0.32, 0.60] & 0.67 [0.48, 0.92]\\
0.1 & 16 & 0.59 & 0.32 [0.23, 0.40] & 0.64 [0.50, 0.81]\\
\end{tabular}
\end{ruledtabular}
\end{table}

\paragraph*{Closed and replenished boxes.}
Reference~\cite{Budker:2023sex} finds that the central density grows in
periodic boxes at $\xi=1.5$ and above, where our direct $1s$ rate is
negative up to $\xi\simeq5.83$. We repeat these simulations following its
Appendix D and then replenish the wind in the same box. For these runs we
measure lengths in $1/(mv_0)$, times in $1/(mv_0^2)$ and densities in $n$,
so that $\tr=\geff^{-2}$. The box has side 40 and $64^3$ points, the time
step is 0.1 and $\geff=0.006$. The potential is $-\xi/(2\pi r)$ at the
minimum-image distance $r$, smoothed as for a uniform sphere of radius
0.8. The initial field is a sum of plane waves with moduli proportional to
$e^{-|\bk-\hat{\mathbf z}|^2/2}$ and independent random phases. We apply no
spectral filter. Our setup differs from Ref.~\cite{Budker:2023sex} in that
it starts from plane waves instead of scattering states and uses $g>0$ at
$\xi=3$ instead of $g<0$. The minimum-image distance is our choice, since
that work does not specify this point. The lowest box level has
$E_1=-0.0280$ at $\xi=1.5$ and $-0.1061$ at $\xi=3$, which gives
$|E_1|\tr\simeq780$ and $2900$. The ground state is
therefore well resolved in energy.

In the replenished runs we update the field every 20 time units according
to
\begin{equation}
 \psi\to(1-\mathcal Q)\psi+q\,\mathcal Q\psi+\sqrt{1-q^2}\,\mathcal Q\chi,
 \qquad q=e^{-20\kappa},\qquad \kappa=10^{-3}.
 \label{sm:eq:replenish}
\end{equation}
Here $\chi$ is a new random wind with the same mean spectrum and
$\mathcal Q$ removes the five lowest box levels. The update therefore never
changes the occupation of these levels directly. In a test with negligible
coupling they stay constant to better than $1\%$ over 1000 time units. We
choose $\kappa$ well above the rate at which the closed box initially loses
mean momentum, $(2.5$--$5)\times10^{-5}$, and well below $|E_1|$. An absorbing
layer at the boundary is not an option at $\xi=1.5$, because the tail of
the ground state reaches it and would drain much faster than $|\Gd_{1s}|$.

\begin{table}[ht]
\caption{Closed and replenished boxes at $\geff=0.006$ over $3\tr$, with 32
runs each. The growth ratio divides the ensemble mean over the last
$\tr/2$ by that over $0.25<t/\tr<0.75$. Brackets give 95\% intervals from
resampling runs. Occupations are in units $n\Rs^3$, averaged over $t>\tr$
for the replenished boxes. The reference $N_{\rm eq}$ is $D/|G|$ from
Table~\ref{sm:tab:coul}. The last column is the final mean momentum outside
the five lowest levels.}
\label{sm:tab:box}
\begin{ruledtabular}
\begin{tabular}{rlrrrrr}
$\xi$ & Box & Growth of $\rho(0)$ & Growth of $N_{1s}$ & $N_{1s}$ &
 $N_{\rm eq}$ & $\langle k_z\rangle/(mv_0)$\\\hline
1.5 & Closed & 8.77 [8.54, 8.99] & 439 [355, 548] & --- & 0.207 & 0.05\\
1.5 & Replenished & 0.99 [0.98, 1.01] & 1.01 [0.62, 1.65] & 0.198(14) & 0.207 & 0.99\\
3 & Closed & 18.8 [17.8, 19.8] & 259 [205, 349] & --- & 2.01 & 0.04\\
3 & Replenished & 1.00 [0.95, 1.04] & 0.99 [0.72, 1.34] & 1.81(13) & 2.01 & 0.98\\
\end{tabular}
\end{ruledtabular}
\end{table}

\begin{figure}[ht]
\centering
\includegraphics[width=6.2in]{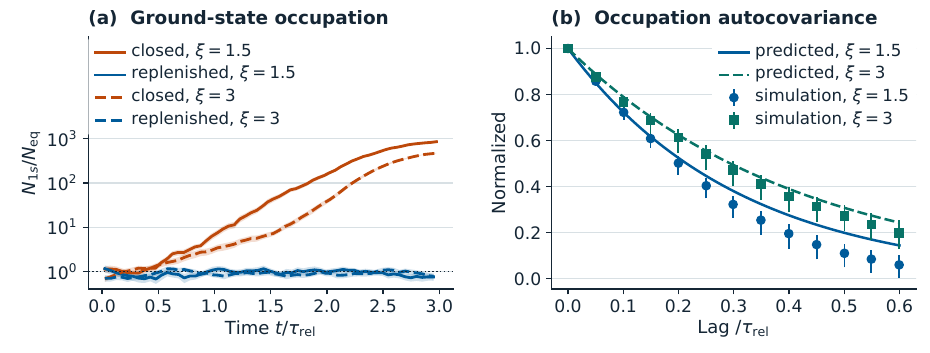}
\caption{Closed and replenished boxes. Figure~\ref{fig:box} of the Letter shows the
central density of the same runs and the mean momentum outside the five lowest
levels. (a) $1s$ occupation in
units of the kinetic value $\Neq$ of Table~\ref{sm:tab:box}. (b) Autocovariance of
the $1s$ occupation in the replenished boxes, normalized at zero lag, and the
predicted $e^{\Gd_{1s}t}$. Bands in (a) are standard errors over 32 runs. Bars in
(b) are 68\% intervals from resampling seeds.}
\label{sm:fig:box}
\end{figure}

\paragraph*{Loss of the wind in a closed box.}
The closed box reproduces the reported growth
[Table~\ref{sm:tab:box}, Fig.~\ref{sm:fig:box}, and Fig.~\ref{fig:box} of the Letter]. The contact interaction conserves
the total momentum, so the wind can lose it only to the external
potential. In a periodic box the same waves pass the Sun many times, and
at $2\tr$ the mean momentum has fallen below a tenth of its initial value.
The $1s$ occupation exceeds three times its mean over the first $\tr/4$
once about half ($\xi=1.5$) to two thirds ($\xi=3$) of the mean momentum
is lost. The central density exceeds $1.5$ times its own mean over that
interval only after about three quarters is lost. A nearly isotropic gas
need not damp the ground state.
For the angular average of the benchmark wind the direct coefficient at
$\xi=3$ is $+0.534$ (Sec.~\smref{2}).

The initial rate of momentum loss hardly depends on the coupling, whereas
$\tr=\geff^{-2}$ does. A closed box with $\geff=0.03$ at $\xi=3$ still
retains $81\%$ of its mean momentum after $3\tr$. There the growth ratio of
$\rho(0)$ is only $1.12\,[1.06,1.18]$ and that of $N_{1s}$ is
$1.26\,[0.88,1.81]$ (32 runs, dotted curves in Fig.~\ref{fig:box} of the Letter). Closed
boundaries alone thus do not cause the growth.

\paragraph*{Decay rate from fluctuations.}
In the replenished boxes $\rho(0)$ and $N_{1s}$ stay constant, and $N_{1s}$
agrees with the kinetic value. The initial occupation is already close to
that value, so we also measure the rate itself. For a mode driven by a
random source, Eq.~\eqref{eq:ode} of the Letter implies that the autocovariance of
$N_{1s}$ decays as $e^{\Gd_{1s}t}$. We fit this form at lags up to
$0.4\tr$ for $t>\tr/2$. The fit pools the 32 runs of Table~\ref{sm:tab:box}
with 16 runs at $\kappa=3\times10^{-3}$ and 16 in which $\mathcal Q$ removes
only the $1s$ level. Runs with equal seeds share random numbers and can be
strongly correlated, so we resample whole seeds. The results are
\[
 \Gd_{1s}\tr=-3.6\ [-4.7,-3.0]\quad(\xi=1.5),\qquad
 \Gd_{1s}\tr=-2.5\ [-3.8,-2.0]\quad(\xi=3),
\]
with 95\% intervals, compared with $-3.23$ and $-2.36$ in
Table~\ref{sm:tab:coul}. Maximum lags of $0.2\tr$ and $0.6\tr$ give values
between $-3.3$ and $-3.8$ and between $-2.5$ and $-2.6$. The 32 runs of
Table~\ref{sm:tab:box} alone give $-3.6\,[-4.8,-2.8]$ and
$-3.5\,[-4.6,-2.8]$, so the pooled value at $\xi=3$ depends on the added
runs. Linear exchange with the second shell would add an outflow of about
$0.1$ and $0.3$ to the two predictions if its weak-binding law held at
these bindings. We fixed the growth criteria before the production runs
but chose this fit afterwards.

\paragraph*{Checks and scope.}
Replenished runs at $\kappa=3\times10^{-3}$, or with only the $1s$ level
protected, also show no growth of $\rho(0)$, with ratios between 0.95 and
1.02. We had required the upper 95\% limit of both growth ratios to stay
below 2. All replenished sets meet this except $N_{1s}$ at $\xi=1.5$ and
$\kappa=3\times10^{-3}$, with $1.33\,[0.71,2.41]$ from 16 runs. Its mean
occupation $0.197(31)$ agrees with the kinetic value.

For the closed box at $\xi=1.5$, halving the time step gives a growth ratio
of $8.68\,[8.40,8.95]$ and a smoothing radius of 0.3 gives
$9.19\,[8.88,9.49]$ (16 runs each). On $128^3$ points with time step 0.05
the mean $\rho(0)$ for $1.5<t/\tr<2$ is $4.5(3)$ (8 runs), compared with
$4.6(2)$ in Table~\ref{sm:tab:box}. The energy of the closed boxes is
conserved to $8\times10^{-4}$ or better, except for one run at $\xi=3$
($1.6\times10^{-3}$) and one on the fine grid ($1.2\times10^{-3}$). Both
deviations appear late, when the bound state is heavy. Omitting the run at
$\xi=3$ leaves the final $\rho(0)\simeq40$ unchanged.

The reference values assume a point mass and an infinite volume, whereas
the smoothing raises $E_1$ by $2\%$ at $\xi=1.5$ and $7\%$ at $\xi=3$. These
runs test the sign of the rate in a steady wind at two bindings and one
coupling. They do not locate the sign change near $\xi=5.83$.

\phantomsection\pdfbookmark[1]{S4. Wind models and the solar response}{smsec4}
\section*{S4. Wind models and the solar response}
\label{sec:sm4}
\paragraph*{Wind models.}
Use $v_{\rm ref}=240\,{\rm km/s}$ as the velocity unit, with fixed
$\tau_{\rm ref}=m v_{\rm ref}^2/(g^2 n^2)$.
For $\mathbf v=\bu+\mathbf v_\odot$, the first eight winds have
$P(\bu)=P_{\rm gal}(\mathbf v)\propto e^{-v^2/v_0^2}\Theta(v_{\rm esc}-v)$,
normalized after truncation. The scale, drift and cut rows of Table~\ref{sm:tab:vel} vary one input at a time.

SHM$^{++}$~\cite{Evans:2018bqy} adds a 20\% radially biased Gaia Sausage component.
Each Gaussian is normalized inside the same escape sphere. The added component has uncut variances
\begin{equation}
 \sigma_r^2=\frac{3v_0^2}{2(3-2\beta)},\qquad
 \sigma_\theta^2=\sigma_\varphi^2=(1-\beta)\sigma_r^2,\qquad \beta=0.9 .
\end{equation}
Here $\mathbf v_\odot=(11.1,245.2,7.3)\,{\rm km/s}$ in inward radial, azimuthal and vertical components.

\begin{table}[ht]
\caption{Shallow rates of the nine wind models in units of
$1/\tau_{\rm ref}$. $G=G_1-G_2$ uses unrounded rates. Speeds are in $\mathrm{km/s}$. The benchmark cut is negligible.}
\label{sm:tab:vel}
\begin{ruledtabular}
\begin{tabular}{lrrrrrr}
Model & $v_0$ & $|\mathbf v_\odot|$ & $v_{\rm esc}$ & $G_1$ & $G_2$ & $G$\\\hline
Benchmark & 240 & 240 & 1800 & 3.838 & 7.372 & $-3.534$\\
Reference & 238 & 250 & 544 & 3.643 & 7.559 & $-3.917$\\
Scale & 220 & 250 & 544 & 3.640 & 8.521 & $-4.881$\\
Scale & 250 & 250 & 544 & 3.610 & 7.026 & $-3.416$\\
Drift & 238 & 232 & 544 & 4.116 & 7.709 & $-3.594$\\
Drift & 238 & 265 & 544 & 3.262 & 7.422 & $-4.160$\\
Cut & 238 & 250 & 500 & 3.684 & 7.735 & $-4.051$\\
Cut & 238 & 250 & 600 & 3.614 & 7.455 & $-3.840$\\
SHM$^{++}$ & 233 & 245.56 & 528 & 3.493 & 8.157 & $-4.663$\\
\end{tabular}
\end{ruledtabular}
\end{table}

In the solar frame write $P(u\mathbf e)u^2du\,d\Omega
=h(u)F_u(\mathbf e)du\,d\Omega/(4\pi)$. For real spherical harmonics $Y_{\ell m}$ orthonormal under $d\Omega/(4\pi)$,
write $A_{\ell m}(u)=\int F_u Y_{\ell m}\,d\Omega/(4\pi)$. The addition theorem
gives the opening-angle weights in Eq.~\eqref{sm:eq:sign},
\[
 C_{ad}(t)=\sum_{\ell,m} A_{\ell m}(a) A_{\ell m}(d) P_\ell(t).
\]
Here $t=0$ gives gain and $t=a/d$ gives loss on $0<a<d$,
with common measure $4\pi h(a)h(d)\,da\,dd/(ad)$. We split both
speed integrals at $v_{\rm esc}-|\mathbf v_\odot|$ and stop at
$v_{\rm esc}+|\mathbf v_\odot|$. We use $n_q$ Gauss--Legendre nodes per
speed segment and over the allowed polar cosine about $\mathbf v_\odot$,
with $2n_q$ azimuths for SHM$^{++}$. Changing $(n_q,\ell_{\max})$ from
$(40,22)$ to $(48,32)$ changes $G$ by less than $10^{-8}$.

As a check, integrate $4\pi r P(r\mathbf e)\,dr\,d\Omega_{\mathbf e}$
against the plane integral of $P(\bu)$ at $\bu\cdot\mathbf e=0$ for
capture and twice that at $\bu\cdot\mathbf e=r$ for stripping. The
fine rates agree with these independent integrals within
$4\times10^{-7}$. All nine models give $G_1<G_2$, as Table~\ref{sm:tab:vel} shows.

\paragraph*{Solar relaxation and the density at Earth.}
For $g=-1/(8f_a^2)$ and the benchmark density and speed of the Letter,
\begin{equation}
 \tr=\frac{64 f_a^4 m^3 v_0^2}{\rdm^2}
 \simeq9.06\,{\rm Gyr}\left(\frac{f_a}{10^8\,{\rm GeV}}\right)^4
 \left(\frac{m}{10^{-14}\,{\rm eV}}\right)^3 .
\end{equation}

For the Sun $\xi\simeq0.5873\,(m/10^{-14}\,{\rm eV})$. Put $y={\rm GeV}/f_a$,
$T(m)=\tr(m,y=1)$ and $H=-G>0$. The contour $\te=t_\odot=4.6$ Gyr
in Fig.~\ref{fig:solar} of the Letter has $y=[T(m)/(H t_\odot)]^{1/4}\propto m^{3/4}$
for constant $H$. The dashed curve uses $H_{\rm old}=\xi^4/11.43$
[Eq.~(50) of Ref.~\cite{Budker:2023sex} with $A=0.21$], giving $y_{\rm old}\propto m^{-1/4}$.
At the arrow ($m=4.5\times10^{-15}$ eV), $y_{\rm old}=4.53\times10^{-8}$
and $y=4.75\times10^{-9}$ give $y_{\rm old}/y=9.54$ before rounding.

For $\xi\le0.3$ use $H=3.5341$, $G_1+G_2=11.2106$ and
$D/\xi^3=0.20653$ (Appendix~\ref{app:directions}). Above this point interpolate the logarithms of
all three quantities linearly in $\ln\xi$ using the unrounded entries of Table~\ref{sm:tab:coul} through $\xi=5.5$.
The dotted line connects the shallow result to $\xi=1$.

\begin{figure}[ht]
\centering
\includegraphics[width=6.2in]{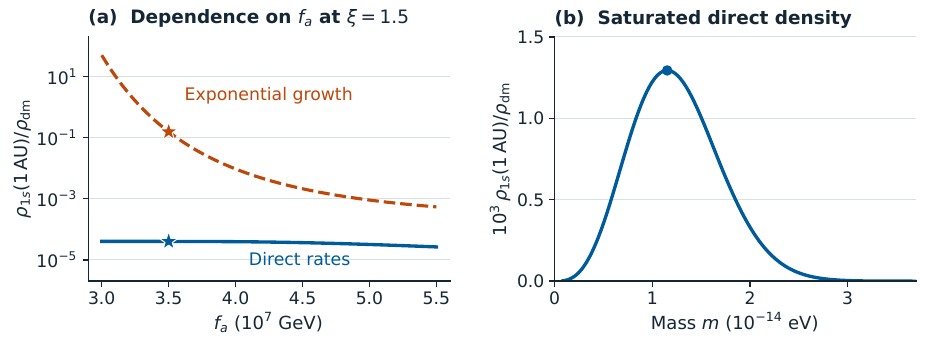}
\caption{Density of the solar $1s$ state at 1 AU. (a) Dependence on $f_a$ at
$\xi=1.5$ after 4.6 Gyr. The dashed curve is the exponential growth
prescription of Ref.~\cite{Giffin:2026earth}, and the solid curve uses the
direct rates. Stars mark $f_a=3.5\times10^7$ GeV as in Fig.~\ref{fig:solar} of the Letter.
(b) Saturated density for the direct rates. It does not depend on $f_a$ and
bounds the direct density at all times while the rate is negative.}
\label{sm:fig:earth}
\end{figure}

While $G<0$ an initially empty level stays below its plateau, so
Eq.~\eqref{eq:solar} of the Letter gives
\[
 \frac{\rho_{1s}(r,t)}{\rdm}\le\frac{D}{\pi|G|}e^{-2r/\Rs} ,
\]
which depends on $m$ but not on $f_a$. Since $\Rs\propto m^{-2}$, the bound at
$r=1$ AU has a maximum [Fig.~\ref{sm:fig:earth}(b)]. With the interpolation above
it is $1.29\times10^{-3}$ at $\xi=0.68$, or $m=1.15\times10^{-14}$ eV. The
plane-wave rates at this binding give $1.31\times10^{-3}$.

At the star in Fig.~\ref{fig:solar} of the Letter, $\xi=1.5$, $m=2.554\times10^{-14}$ eV
and $f_a=3.5\times10^7$ GeV give $\tr=2.264$ Gyr and $\Rs=0.2702$ AU.
With $D$ and $G$ from Table~\ref{sm:tab:coul}, Eq.~\eqref{eq:solar} of the Letter gives
$\te=\tr/|G|=0.701$ Gyr and $99.86\%$ of the plateau
at $t_\odot$. For the same inputs, Eqs.~(5)--(11) of Ref.~\cite{Giffin:2026earth}
give $t_{\rm lin}=0.3\tr=0.679$ Gyr, $\rho_{\rm lin}/\rdm=0.795$
and $t_{\rm crit}\simeq8.94$ Gyr. Since $t_{\rm lin}<t_\odot<t_{\rm crit}$,
their prescription is still on the exponential branch. At $r=1$ AU,
\[
 \frac{\rho_{1s}^{\rm direct}}{\rdm}=
 \frac{D}{\pi |G|}\left(1-e^{-t_\odot/\te}\right)e^{-2r/\Rs}
 \simeq4.01\times10^{-5},\qquad
 \frac{\rho_{1s}^{\rm exp}}{\rdm}=
 \frac{\rho_{\rm lin}}{\rdm}e^{t_\odot/t_{\rm lin}-1}e^{-2r/\Rs}
 \simeq0.156 .
\]
Both densities refer to the bound component alone. The exponential result
depends strongly on $f_a$ because $t_{\rm lin}\propto f_a^4$ enters the exponent
[Fig.~\ref{sm:fig:earth}(a)]. For $f_a=3$ and $4\times10^7$ GeV the exponential
prescription gives $50$ and $0.0095$, while the direct result stays at
$4.02\times10^{-5}$ and $3.93\times10^{-5}$. For $f_a\lesssim2.98\times10^7$ GeV
at this mass, $t_{\rm crit}<t_\odot$ and their growth ends before the present.

\paragraph*{Structure formation.}
The dash-dotted line in Fig.~\ref{fig:solar} of the Letter is the approximate bound of
Ref.~\cite{Budker:2023sex}, which requires that self-interactions do not alter
density perturbations at comoving momenta up to
$1\,{\rm Mpc}^{-1}$ from matter-radiation equality on. Its Eq.~(63) gives
\[
 y\le2.7\times10^{-7}\,\frac{m}{10^{-14}\,{\rm eV}},\qquad
 f_a\ge3.7\times10^6\,{\rm GeV}\,\frac{10^{-14}\,{\rm eV}}{m}.
\]
The entire blue region lies below this line by a factor of at least $2.5$ in
$y$, and the star by a factor of $24$. The earlier contour crosses the line at
$m\simeq2.0\times10^{-15}$ eV. For attractive self-interactions, as
assumed here, growth of perturbations during radiation domination could make
the bound on $f_a$ about ten times stronger. Reference~\cite{Budker:2023sex}
calls this estimate indicative. It would exclude the upper end of the arrow but
neither its lower end nor the star, which would stay below the line by factors
of $2.6$ and $2.4$. Along the whole lower edge of the blue region the factor is
at least $1.7$.

\paragraph*{Resolution criterion for Fig.~\ref{fig:solar}.}
For the first excitation gap
$\Delta=3|E_1|/4=3m v_0^2\xi^2/(32\pi^2)$, the blue region satisfies
$\te<t_\odot<\te^{\rm old}$ and
\[
 \epsilon_{\rm kin}=\frac{G_1+G_2}{\tr\Delta}\le\epsilon,\qquad
 \epsilon_{\rm wind}=\frac{4|g|n\,\xi\,\operatorname{erf}(1)}{\Delta}\le\epsilon,
 \qquad \epsilon=0.1 .
\]
We use the sum of the positive rates as a diagnostic of the collision
scale because their difference can vanish by cancellation. The sum does not
measure a microscopic linewidth. Hatching marks where the two
diagnostics fail to establish the chosen factor of ten in scale separation. Both ratios increase with $y$ at fixed
mass. At the upper end of the arrow they are $6.22\times10^{-5}$ and
$0.0815$, respectively, so the full arrow passes both tests.

To bound the differential shift, use the continuum factors $C_K$ and
$w_K(\sigma)$ of Appendix~\ref{app:limit}, with $u=k/(mv_0)$ and $\eta=\xi/(2\pi)$. At fixed $K=u/\eta>0$, as $\sigma\to\infty$ the asymptote of
$\,{}_1F_1(i/K;1;iK\sigma)$ gives
$|w_K|^2\to e^{-\pi/K}/|\Gamma(1-i/K)|^2=|C_K|^{-2}$
(\href{https://dlmf.nist.gov/13.7.E2}{NIST DLMF 13.7.2} and
\href{https://dlmf.nist.gov/5.4.E3}{5.4.3}).
The decreasing quantity $\sigma|w_K'|^2+|w_K|^2$ thus stays above
$|C_K|^{-2}$. Since both $|w_K'|$ and $\sqrt{\sigma}|w_K'|$ are at most one (Appendix~\ref{app:limit}),
\[
 K\sigma|w_K'|^2\le(2+\sqrt{\sigma})|w_K'|\le3,\qquad
 1-3|C_K|^2/K\le |C_K w_K|^2\le 1+2\pi/K .
\]
For $K\ge2\pi$ we have $|C_K|^2\le2$, and for $K<2\pi$ the lower
bound $|C_K w_K|^2\ge0$ suffices. Thus the absolute deviation from
unity is at most $2\pi/K$ everywhere. For the drifting benchmark,
averaging over independent incident waves yields
\[
 \left\|n_{\rm wind}(\mathbf r)-n\right\|_\infty
 \le n\,\xi\langle u^{-1}\rangle=n\,\xi\,\operatorname{erf}(1).
\]
Subtract the common shift $2gn$. The operator norm of the remaining
potential $2g(n_{\rm wind}-n)$ bounds the shift of either level,
including the eigenvalues obtained by diagonalizing the degenerate
second shell. Twice that norm bounds the gap change, giving
$\epsilon_{\rm wind}$ for the imposed wind alone.

\phantomsection\pdfbookmark[1]{S5. The shallow limit with Coulomb continuum states}{smsec5}
\section*{S5. The shallow limit with Coulomb continuum states}
\label{sec:sm5}
\paragraph*{Statement.}
Take the classical, order-$g^2$ collision operator for a maintained
random-phase reservoir. Take the weak-coupling limit first, at fixed
$\xi$, and consider finite $t/\tr$. Assume a fixed, bounded,
piecewise smooth velocity density $P$ with rapid decay. Its boundary may
be piecewise smooth, such as a spherical escape cut. Then the direct
source and both stimulated coefficients for each fixed $i$ approach the
free expressions of the Letter. The error is $o(1)$ in kinetic
units, without a power assigned to the Coulomb correction.

We use the notation and bounds of Appendix~\ref{app:limit} with $\eta=\xi/(2\pi)$ and
$K=u/\eta$. The Coulomb factors obey $|C_K|^2\le1+2\pi/K$. Uniformly in
the continuum velocities $|w|\le1$, $|w'|\le1$ and
$|F_i(\mathbf Q)|\le c_i/(1+Q^2)$, where
$\bq=\bu_1+\bu_2-\bu_3=\eta\mathbf Q$ in wind units and
$|M_i|^2=\Rs^3|C_{K_1}C_{K_2}C_{K_3}F_i|^2$. It remains to control slow
waves and to sum the exchange over final levels.

\paragraph*{Slow particles and the shell.}
With $P_j=P(\bu_j)$ and $f_3=f(mv_0\bu_3)$,
the gain in kinetic units becomes
\begin{equation}
 4\pi\int\frac{d^3Q}{(2\pi)^3}\int d^3u_1\,d^3u_2\,
 P_1P_2\,|C_{K_1}C_{K_2}C_{K_3}F_i|^2
 \delta\!\left(\frac{q^2+\eta^2/\nu^2}{2}
       -(\bu_1-\bq)\cdot(\bu_2-\bq)\right).
\end{equation}
Use $2P_2P_3$ for stripping and $P_1P_2 f_3$ for the source.
On shell $u_3^2=u_1^2+u_2^2+\eta^2/\nu^2$, so $|C_{K_3}|^2$
is bounded for fixed $\nu$. For $\eta\le1$ the remaining factors
are bounded by constants times $1+1/u_j$. With $\bu$ the outer
weighted velocity the shell gives a Jacobian $1/|\bu-\bq|$
and a plane integral for the other velocity. For loss take $\bu=\bu_2$.
The weight $P_3$ is then a translate on the plane of $\bu_1$.

The integral of the inner weight times $1+1/u_{\rm in}$ is bounded
uniformly over planes and translations. Inside $u_{\rm in}<\delta$
it is $O(\delta)$ by boundedness and the two-dimensional area element.
For the outer integral use
$2/(u|\bu-\bq|)\le u^{-2}+|\bu-\bq|^{-2}$. Integrals of either
singularity over $u<\delta$ are $O(\delta)$ uniformly in $\bq$
and the full weighted integrals are bounded. These estimates also
cover $u_3<\delta$. For fixed $\mathbf Q$ away from the small speed
balls, plane coordinates now give the free shell by dominated
convergence. Spherical boundaries intersect almost every such plane
in sets of zero area. Restore the balls and integrate in $\mathbf Q$
using the majorant $c_i^2(1+Q^2)^{-2}$. Only at this step does
Parseval's identity give unit weight for the limiting transform of
$\Phi_i$. Polarization gives the identity matrix in any fixed
degenerate subspace for the mode dependence of each leading kernel.

\paragraph*{Total exchange out of a fixed level.}
We bound the coefficient of the linear loss to other bound levels.
This step requires a sum over final states, unlike the direct limit.
Let $\bq=\bu-\mathbf p=\eta\mathbf Q$ for dimensionless continuum
velocities and $\Delta_{ji}=(E_j-E_i)/(mv_0^2)$. The exchange delta
function fixes $u_\parallel=q/2+\Delta_{ji}/q$ along $\bq$.
Set $\mathcal C(u)=C_{u/\eta}$ and write $w_u$ for the corresponding
Kummer factor. We find
\begin{equation}
 W_{ij}\tr=8\pi\eta^2\int\frac{d^3Q}{Q}\int d^2u_\perp\,
 P(\bu)P(\mathbf p)|\mathcal C(u)\mathcal C(p) F_{ji}|^2,\qquad
 F_{ji}=\int d^3z\,e^{i\mathbf Q\cdot\mathbf z}
 \Phi_j^*\Phi_i w_u w_p^* .
 \label{sm:eq:totalW}
\end{equation}
Move $1-\Delta$ onto the product in $F_{ji}$. Although the energy shell
depends on $j$, the bounds
on the Kummer factors are uniform in the two velocities.
Use $\Delta\Phi_j=-2(E_j+1/r)\Phi_j$ in
Bohr units for its second derivative. Cross terms contain at
most one derivative of $\Phi_j$. These estimates give
$(1+Q^2)|F_{ji}|\le B_j$ with
\begin{equation}
 B_j=c_i\int d^3z\,\beta(r)
 \left[(1+1/r)|\Phi_j|+|\nabla\Phi_j|\right].
\end{equation}
The weight $\beta=e^{-a\sqrt{1+r^2}}$ with $0<a<1/\nu_i$
decays more slowly than the fixed state's exponential, absorbing
all polynomial factors. The constant $c_i$ is independent of $j$
since $|E_j|\le1/2$.

To prove square summability let $h$ be a normalized finite combination
of bound states of $H=-\Delta/2-1/r$. Then $\|Hh\|_2\le1/2$.
Negative energy and Hardy's inequality imply
$\|\nabla h\|_2^2/2\le\langle h,r^{-1}h\rangle\le2\|\nabla h\|_2$,
so $\|\nabla h\|_2\le4$ and
$\|\Delta h\|_2\le 2\|Hh\|_2+4\|\nabla h\|_2\le17$.
The embedding $H^2(\mathbb R^3)\subset L^\infty$ gives
$\|h\|_\infty\le C$ uniformly. For any finite set $J$,
$\sum_{j\in J}|\Phi_j(\mathbf z)|^2=
\sup_{\sum_{j\in J}|a_j|^2=1}|\sum_{j\in J}a_j\Phi_j(\mathbf z)|^2
\le C^2$. Increasing $J$ thus bounds the full pointwise sum.
Integration by parts gives
\begin{equation}
 \int\beta|\nabla\Phi_j|^2\,d^3z
 =\int\left[2\beta(E_j+1/r)+\tfrac12\Delta\beta\right]|\Phi_j|^2\,d^3z .
\end{equation}
The sum converges since $|\Delta\beta|\le C\beta$ and
$\beta(1+1/r)$ is integrable. Cauchy--Schwarz bounds $B_j^2$
by a constant times $\int\beta[(1+1/r)^2|\Phi_j|^2+
|\nabla\Phi_j|^2]\,d^3z$. Since $r^{-2}$ is locally integrable,
summing this bound gives $\sum_j B_j^2<\infty$.

One longitudinal magnitude is at least $q/2$ and the other speed
is at least $|\bu_\perp|$. Thus $|\mathcal C(u)\mathcal C(p)|^2\le
(1+4\pi/Q)(1+2\pi/|\bu_\perp|)$ for $\eta\le1$.
Both speeds exceed or equal $|\bu_\perp|$.
Rapid decay therefore bounds the remaining transverse integral by
a constant times $\int_0^\infty (s+2\pi)(1+s)^{-4}ds$, independently
of $j,Q$ and $\eta$. All summands are nonnegative, so we can sum
the majorants before integrating in $Q$. Consequently
\begin{equation}
 \sum_{j\ne i} W_{ij}\tr
 \le C_i\eta^2\left(\sum_j B_j^2\right)
 \int_0^\infty\frac{Q+4\pi}{(1+Q^2)^2}\,dQ=O_i(\eta^2).
\end{equation}
This controls a row of the linear exchange matrix for a fixed
initial state. It bounds neither the total source summed over all
levels nor influx from arbitrary, possibly large, populations.
The sum is over kernels defined level by level in the weak-coupling
limit. It does not require the whole Rydberg spectrum to be
resolved at any finite coupling.

\paragraph*{Leading exchange between fixed levels.}
For fixed $i,j$ and continuous $P$ the same majorant, divided by
$\eta^2$, justifies Eq.~\eqref{eq:wlim} of the Letter. At each $Q>0$,
$\Delta_{ji}=O(\eta^2)$ makes both longitudinal
velocities $O(\eta)$, whereas $\bu_\perp$ is common to both legs.
For $\bu_\perp\ne0$, $|\mathcal C|\to1$ on both legs and
$w_u w_p^*\to1$ at fixed $\mathbf z$. Dominated convergence then gives
the limit.

For $1s\to2s$ in the benchmark wind the squared form factor is
$H(Q)=32Q^4/(Q^2+9/4)^6$. Its integral with measure $Q\,dQ$ is
$(8/15)(4/9)^3$. Multiplication by the angular factor
$8\sqrt{\pi/2}\,\operatorname{erf}(\sqrt2)$ gives
\begin{equation}
 \lim_{\eta\to0}\frac{W_{1s,2s}\tr}{\eta^2}\simeq 0.448102,\qquad
 \lim_{\xi\to0}\frac{W_{1s,2s}\tr}{\xi^2}\simeq 0.01135.\label{sm:eq:Ws}
\end{equation}
The same limit summed over the three $2p$ states is
$\sum_mW_{1s,2p_m}\tr/\xi^2\to0.01703$.

\phantomsection\pdfbookmark[1]{S6. How angular structure fixes the sign}{smsec6}
\section*{S6. How angular structure fixes the sign}
\label{sec:sm6}
\paragraph*{A spherical bath in relative motion.}
Assume the regularity in Sec.~\smref{5} and a radial density positive on
some interval of nonzero width. No monotonicity is required.
After the projection in Sec.~\smref{5} the free collision integral conserves
momentum as well as energy. For $P(\bu)=F(|\bu-\mathbf b|^2)$
translate all four velocities to the bath frame. The target has
velocity $-\mathbf b$ and squared speed $e=b^2>0$. Such a translation
of the free kernel is legitimate only after matching. At finite
binding the external potential selects its own frame.

For four magnitudes $b,p_1,p_2,p_3$ on the energy shell, integrate the
momentum delta function over the three bath directions at fixed target
direction. The angular factor is
\begin{equation}
 \frac{4\pi^2}{b p_1 p_2 p_3}
 \left|[|p_1-p_2|,p_1+p_2]\cap[|b-p_3|,b+p_3]\right|
 =\frac{8\pi^2\min(b,p_1,p_2,p_3)}{b p_1 p_2 p_3}.
\end{equation}
Indeed the convolution of the first two spheres at total magnitude
$P$ is $2\pi/(p_1p_2P)$ on their allowed interval. Integrating the
third direction contributes $2\pi P\,dP/(bp_3)$. Equal sums of
squared speeds imply that the interval with the smaller upper
endpoint has the larger lower endpoint.

Use the squared speeds $x,y$ of the two weighted legs and integrate
the energy delta function over the third squared speed $z$. With
$W(z)=\sqrt{\max(0,\min(e,x,y,z))/e}$ the result is
\begin{equation}
 \mathcal G=8\pi^3\int_0^\infty dx\,dy\, F(x)F(y)
 \left[W(x+y-e)-W(e+x-y)-W(e+y-x)\right].
 \label{sm:eq:radial}
\end{equation}
Here $dx\,dy$ includes the two radial Jacobians and
$\delta((p_1^2+p_2^2-p_3^2-e)/2)$ supplies a factor of two.
For $x\ge y$, $W(e+x-y)$ already attains the maximal value
$\sqrt{\min(e,y)/e}$. The last term is strictly negative in a band around
$x=y>0$, giving a strict contribution wherever $F$ is positive on an interval.
The nonpositive sign follows from the zero-cutoff kernel inequality
in the proof of Lemma~2.7 of Ref.~\cite{Escobedo:2015} with the
gain-minus-loss convention. The band near equality makes damping strict.

\paragraph*{Opening angles and multipoles.}
Draw two waves independently from the wind. Given their speeds $a,d$, let
$C_{ad}(\mu)/2$ be the probability density of the cosine $\mu$ of their
opening angle. The delta functions weight capture by $C_{ad}(0)/(2ad)$
and one loss by $\Theta(d-a)C_{ad}(a/d)/(2ad)$. Symmetrization gives
\begin{equation}
 \mathcal G=2\pi\,\mathbb E_{a,d}
 \frac{C_{ad}(0)-C_{ad}(\min(a,d)/\max(a,d))}{ad} .
 \label{sm:eq:sign}
\end{equation}
A relative excess of perpendicular pairs thus favors growth. Isotropic
directions have $C_{ad}=1$, and both rates then equal
$2\pi\langle u^{-1}\rangle^2$. For $F_a=1+c(a)P_\ell(\cos\theta)$ the
rotation average in Sec.~\smref{4} gives
$C_{ad}(t)=1+c(a)c(d)P_\ell(t)/(2\ell+1)$.

\begin{figure}[t]
\centering
\includegraphics[width=4.9in]{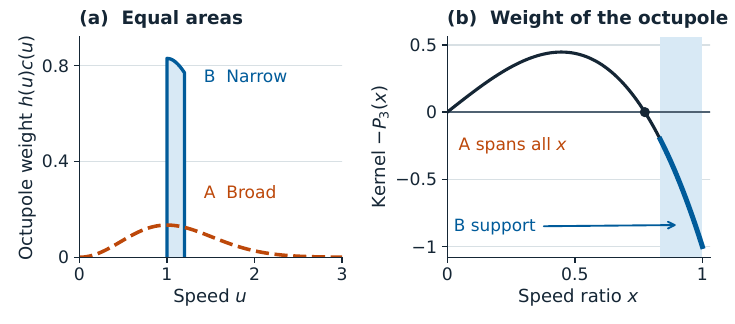}
\caption{Two winds with identical speed and angular distributions but opposite
net rates. (a) Octupole profiles of the two winds, which have
equal area. Here $h$ is the speed density and $c$ the octupole amplitude.
Speed and direction are independent in A. (b) Weight of the
octupole in the net rate, through stripping, in the shallow limit. B
samples only the blue interval, A the full curve.}
\label{sm:fig:direction}
\end{figure}

For a Maxwell speed distribution and constant $c$, the normalized speed
density of each draw after weighting by $1/(ad)$ is $2ae^{-a^2}$.
Transforming to the ratio $x=\min(a,d)/\max(a,d)$ and the larger speed gives
\begin{equation}
 \mathcal G=\frac{8c^2}{2\ell+1}
 \int_0^1\frac{4x\,dx}{(1+x^2)^2}
 \left[P_\ell(0)-P_\ell(x)\right].
 \label{sm:eq:multipole}
\end{equation}
The integral is $1-\pi/2<0$ for a dipole and $9\pi/2-14>0$
for an octupole. Turning off the anisotropic part smoothly for $u<\delta$
regularizes the angular dependence at the origin and changes the result
by $O(\delta^2)$.

\paragraph*{Two winds with the same marginals.}
Figure~\ref{sm:fig:direction} shows that the correlation between speed and
direction can decide the sign. Both winds have an octupole
$P_3(\cos\theta)$ on a Maxwell speed distribution. In B it sits in a narrow
band of speeds. A is the uncorrelated version of B, with the same octupole
spread evenly over all speeds. Since $P_3(0)=0$, the octupole drops out of
stimulated capture and enters the net rate through stripping, with weight
$-P_3(x)$. In A all speed ratios contribute. In B both speeds must lie in the
band, so $x$ is close to one and the weight is negative. If the same level
starts with two different occupations in the same wind, the source cancels
in their difference, which grows in A and decays in B. Both winds can fill
an empty level.

Explicitly, $h(u)=4u^2 e^{-u^2}/\sqrt\pi$,
$c_B=\mathbf 1_{[1,1.2]}$ and $c_A=p=\int_1^{1.2}h(u)\,du=0.1619074663$.
Both profiles give $\int h c\,du=p$ and thus the same angular marginal.
Orthogonality of $P_3$ to orders zero through two fixes the mean
velocity to zero and the second moments to $\delta_{ij}/2$.
Writing $v$ for the larger speed and $xv$ for the smaller gives
\[
 \mathcal G=-\frac{64}{7}\int_0^1 xP_3(x)\,dx
 \int_0^\infty v^3e^{-(1+x^2)v^2}c(v)c(xv)\,dv .
\]
Equation~\eqref{sm:eq:multipole} gives $\mathcal G_A=(8/7)(9\pi/2-14)p^2=+0.00410937$.
For B the integral has $5/6\le x\le1$ and $1/x\le v\le1.2$,
where $P_3(x)>0$. It gives $\mathcal G_B=-0.01348729$. The sign is the same
for any band $[l,r]$ with $l/r>\sqrt{3/5}$, since $x\ge l/r$.
Both gains equal eight. Direct angular integration without the
addition theorem reproduces both net rates within $5\times10^{-12}$.

The opposite signs do not rely on the strict limit or on the sharp band. With
Coulomb waves at $\xi=0.20$ the net direct $1s$ rate is $+0.0125$ in A and
$-0.0049$ in B. At larger $\xi$ the isotropic part of the rate grows, and the
rate in B turns positive near $\xi=0.25$. Replacing the band and the
uniform amplitude by smooth profiles with the same angular marginal gives
$-0.0103$ for the narrow and $+0.0029$ for the broad profile in the shallow
limit, and $-0.0018$ and $+0.0114$ at $\xi=0.20$. The
ancillary files contain these profiles and the calculation at finite binding.

\end{document}